\documentclass[11pt]{article}

\usepackage[margin=1in]{geometry}
\usepackage{amsmath,amssymb,amsthm}
\usepackage{booktabs}
\usepackage{array}
\usepackage{tabularx}
\usepackage{graphicx}
\usepackage{xcolor}
\usepackage{hyperref}
\usepackage{microtype}

\hypersetup{
  colorlinks=true,
  linkcolor=blue!60!black,
  citecolor=blue!60!black,
  urlcolor=blue!60!black
}

\newtheorem{theorem}{Theorem}
\newtheorem{lemma}{Lemma}[section]

\newtheorem{proposition}{Proposition}[section]
\theoremstyle{definition}

\theoremstyle{remark}
\newtheorem{remark}{Remark}[section]

\newcommand{\F}{\mathbb{F}}
\newcommand{\Z}{\mathbb{Z}}
\newcommand{\TCSF}{\mathrm{TCSF}}
\newcommand{\AG}{\mathrm{AG}}
\newcommand{\PG}{\mathrm{PG}}
\newcommand{\srank}{\operatorname{srank}}
\newcommand{\rank}{\operatorname{rank}}
\newcommand{\aff}{\operatorname{aff}}
\newcolumntype{L}{>{\raggedright\arraybackslash}X}

\title{An Unbounded Characteristic Gap for Maximally Recoverable Grid Codes}
\author{James Kurz\\Filecoin Foundation\\\texttt{james@fil.org}}
\date{January 2027}

\begin{document}

\maketitle

\begin{abstract}
For Maximally Recoverable (MR) grid codes $T_{m\times n}(a, b, h)$ on an $m \times n$ array with $a$ local parities per column, $b$ per row, and $h$ global parities, Brakensiek, Dhar, and Gopi (2026) proved $q(3, n, 1, 1, 1) = n^{1+o(1)}$ over growing primes and left $q(m, n, 1, 1, 1)$ open for fixed $m \ge 4$ between $\Omega(n)$ and $O(n^{m-1})$. We settle $q(m, n, a, 1, 1) = n^{1+o(1)}$ for every fixed $a \ge 1$ and $m \ge a + 2$ over growing prime fields, and establish an unbounded polynomial separation from every fixed characteristic as $m - a$ grows. Using a Full-Rank Circuit Lemma and elementary CRT single-step digit lifting, we prove $q(a + 2, n, a, 1, 1) \le n\exp(O_a(\sqrt{\log n}))$ and uniformly $q(m, n, a, 1, 1) \le n\exp(O_{m,a}((\log n)^{2/3}))$ for all $m \ge a + 3$. In any fixed characteristic $p$, lifting to $(\Z / p^s \Z)[\F_p^d]$ via a path/cycle degree drop together with an exact puncturing reduction for all $T_{m\times n}(a, b, h)$ proves $q_p(m, n, a, b, 1) = \Omega_{p,m,a,b}(n^{1 / \log_p \Gamma_{p, K_{m-a+1}}}) = \Omega_{p,m,a,b}(n^{\Omega_p((m-a)/\log m)})$, where $K_r := \lfloor (r + 3)/2 \rfloor$. Explicit Pascal atoms prove that $K_m$ is the exact ceiling of the unsymmetrized path/cycle linear relaxation over $\mathbb{Q}$ for all $m \ge 3$. At $m = 4$, coupled-support slice rank upgrades $K_4$ to~$4$ ($\Omega(n^{1.2326\dots})$ at $p = 2$), while at $m = 5$ we classify all $52$ cycle partitions and prove $\srank(T_5) = n$ for every binary linear-mask MR code. Finally, for $h \ge 2$ we prove characteristic-free bounds including an all-arcs $h = 2$ bound $q \ge 2^{-1/3} n^{4/3} + \frac{2}{3}n + \Omega_m(n^{2/3})$, $\Omega_{m,h}(n^{2 - 2/\min(m, h+1)})$, a row-saving reduction, and an Unbalanced Hypertree theorem giving $q((h-1)^2 - 1, n, 1, 1, h) = \Omega_h(n^{h - 3/2})$ for all $h \ge 4$.
\end{abstract}

\section{Introduction}
\label{sec:intro}

Maximally Recoverable (MR) grid codes, introduced in the general framework of grid-like topologies by Gopalan et al.~\cite{Gopalan2017}, encode an $m \times n$ array over a finite field $\F_q$ subject to one local parity check per row, one local parity check per column, and $h$ global linear parity checks. A code for the topology $T_{m\times n}(1, 1, h)$ is \emph{Maximally Recoverable} if it recovers every erasure pattern $E \subseteq [m] \times [n]$ that is recoverable by a generic code of the same topology over a sufficiently large field. Let $q(m, n, 1, 1, h)$ denote the minimum field size $q$ over which an MR grid code for $T_{m\times n}(1, 1, h)$ exists, and for a prime $p$, let $q_p(m, n, 1, 1, h)$ denote the minimum size of a characteristic-$p$ field $\F_{p^d}$ admitting such a code.

In the square regime $m = n$ at $h = 1$, Gopalan et al.~\cite{Gopalan2017} established super-polynomial lower bounds $q(n, n, 1, 1, 1) \ge e^{\Omega(\log^2 n)}$, Kane, Lovett, and Rao~\cite{KLR2017} proved an exponential characteristic-free lower bound $q(n, n, 1, 1, 1) \ge 2^{n/2 - 2}$ via the independence number of the Birkhoff polytope graph, and Coregliano and Jeronimo~\cite{CJ2022} sharpened this to $\Omega(1.97^n)$. More recently, Brakensiek, Dhar, and Gopi~\cite{BDG2025}\footnote{All theorem, remark, and corollary numbers cited from Brakensiek, Dhar, and Gopi~\cite{BDG2025} refer to \texttt{arXiv:2509.15013v2}. For readers consulting \texttt{arXiv:2509.15013v1}, the numbering shifts by two: v1 Theorems~11, 14, 15, 17, 18, 20, 24, Remark~25, Corollary~26, and Appendix Theorem~27 correspond to v2 Theorems~13, 16, 17, 19, Corollary~20, Theorems~22, 26, Remark~27, Corollary~28, and Appendix Theorem~29, respectively.} studied the unbalanced regime where $m$ is fixed and $n \to \infty$. At $h = 1$, they proved $q(3, n, 1, 1, 1) = n^{1+o(1)}$ over growing odd prime fields using Behrend $3$-AP-free sets (Theorem~17), and $q(m, n, 1, 1, 1) \le N^{m-1}$ ($N = 2^{\lceil \log_2 n \rceil}$) in general via a binary-encoding construction (Theorem~13). Section~V of~\cite{BDG2025} left open whether the fixed-$m$ field size $q(m, n, 1, 1, 1)$ can be improved below $n^{m-1}$ for $m \ge 4$; here we settle $q(m, n, 1, 1, 1) = n^{1+o(1)}$ for every fixed $m \ge 4$ (extending the $m = 3$ result of~\cite{BDG2025} over growing prime fields) and prove an unbounded polynomial separation from every fixed characteristic as $m$ grows.

\subsection{Main Results}

Because $q(m, n, 1, 1, 1)$ minimizes over all finite fields, our first main theorem settles $q(m, n, 1, 1, 1) = n^{1+o(1)}$ for every fixed $m \ge 4$ (uniformly covering $m \ge 3$, where $m = 3$ is due to~\cite{BDG2025}), while our second proves an unbounded polynomial separation from every fixed characteristic as $m$ grows. Specifically:
\begin{itemize}\itemsep2pt
\item \textbf{Uniform near-linear field size over growing primes for all $T_{m\times n}(a, 1, 1)$ (Theorem~\ref{thm:near-linear}):} Following Gopalan et al.~\cite{Gopalan2017}, let $T_{m\times n}(a, b, h)$ denote the tensor-product $m \times n$ grid with $a$ MDS local parity checks per column of length $m$, $b$ MDS local parity checks per row of length $n$, and $h$ global parity checks. For \emph{every fixed} $a \ge 1$ and $m \ge a + 2$ (new for all $m \ge 4$ at $a = 1$, and for all $a \ge 2$; $(m, a) = (3, 1)$ due to~\cite{BDG2025}), the minimum field size satisfies
\begin{align*}
n &\le q(a + 2, n, a, 1, 1) \le n \exp\!\Bigl(O_a\bigl(\sqrt{\log n}\bigr)\Bigr), \\
n &\le q(m, n, a, 1, 1) \le n \exp\!\Bigl(O_{m,a}\bigl((\log n)^{2/3}\bigr)\Bigr) \qquad (m \ge a + 3),
\end{align*}
attained over growing prime fields $\F_p$ via a Full-Rank Circuit Lemma and PNT-free CRT single-step digit lifting (collapsing the subpolynomial exponent uniformly to $2/3$ for all $m \ge a + 3$).
\item \textbf{Fixed characteristic and exact puncturing for all $T_{m\times n}(a, b, h)$ (Theorem~\ref{thm:unbounded-sep} and Proposition~\ref{prop:puncturing}):} For \emph{every fixed prime} $p$ and \emph{every fixed} $m \ge 3$, every characteristic-$p$ field $\F_{p^d}$ admitting an MR code for $T_{m\times n}(1, 1, 1)$ satisfies
\[
q_p(m, n, 1, 1, 1) = \Omega_{p,m}\!\left(n^{1 / \log_p \Gamma_{p, K_m}}\right) = \Omega_{p,m}\!\left(n^{\Omega_p(m / \log m)}\right),
\qquad K_m := \left\lfloor \frac{m + 3}{2} \right\rfloor,
\]
where $\Gamma_{p, K} := \min_{0 < x < 1} (1 + x + \dots + x^{p-1}) / x^{(p-1)/K} < p$ is the Lov\'asz--Sauermann constant~\cite{LS2019}. In characteristic~$2$, this strengthens to $q_2(m, n, 1, 1, 1) = \Omega_m((n\sqrt{\log n})^{1/H_2(1/K_m)})$. Moreover, Proposition~\ref{prop:puncturing} proves an exact canonical local-kernel puncturing isomorphism $q_p(m, n, a, b, h) \ge q_p(m - a + 1, n - b + 1, 1, 1, h)$ (and identically for $q$) for all $1 \le a < m, 1 \le b < n, h \ge 1$, immediately extending the unbounded characteristic gap to the entire family $T_{m\times n}(a, 1, 1)$ as $m - a \to \infty$ (and transferring all fixed-characteristic and characteristic-free lower bounds to arbitrary $T_{m\times n}(a, b, h)$).
\end{itemize}
In particular, no absolute exponent $C$ independent of $m - a$ satisfies $q_p(m, n, a, 1, 1) = O_{p,m,a}(n^C)$ in any fixed characteristic $p$, whereas over growing primes the exponent is $1 + o(1)$ for every fixed $m > a \ge 1$. Moreover, Theorem~\ref{thm:km-sharp} proves via an explicit Pascal-atom construction that $K_m = \lfloor (m + 3)/2 \rfloor$ is the \emph{exact} ceiling of the entire unsymmetrized path/cycle linear relaxation over $\mathbb{Q}$ (and over $\Z / p^s \Z$ for $p > m$, plus in the $m!$-scaled integral relaxation for all $p$, with explicit labeled non-$S_m$-invariant $\{-1, 0, +1\}$ $\Z$-witnesses with $b(\emptyset) = 1$ for $m \in \{3, 4, 5\}$ and an odd-denominator-$15$ witness directly over $\Z / 2^s \Z$ for $m \in \{5, 6\}$).

At $m = 3$, the characteristic-$2$ MR condition for $T_{3\times n}(1, 1, 1)$ is equivalent to a tricolored sum-free ($\TCSF$) set in $\F_2^d$ (developed in detail together with explicit small-field characteristic-$2$ constructions in our companion paper~\cite{Kurz2026Char2}), which fixes $q_2(3, n, 1, 1, 1) = n^{1/H_2(1/3) + o(1)}$ ($1/H_2(1/3) \approx 1.08897$) via Blasiak et al.~\cite{BCCGNU2017} and Kleinberg--Sawin--Speyer/Pebody~\cite{KSS2018,Pebody2018}. At $m = 4$, Theorem~\ref{thm:unbounded-sep} gives only $K_4 = 3$ (the same exponent as $m = 3$). Theorem~\ref{thm:four-row} breaks the linear relaxation barrier by proving a coupled-support slice-rank lemma that sharpens $K_4$ from $3$ to $4$, yielding $q_2(4, n, 1, 1, 1) = \Omega((n\sqrt{\log n})^{1/H_2(1/4)}) = \Omega(n^{1.23262\dots})$ and $q_p(4, n, 1, 1, 1) = \Omega_p(n^{1/\log_p \Gamma_{p, 4}})$. Proposition~\ref{prop:t5-t6-dichotomy} maps the higher-row tensor frontier: classifying all $B_5 = 52$ set partitions of $T_5$ ($1$ diagonal, $26$ contiguous-arc forbidden, $25$ non-contiguous allowed), it proves a linear-subspace rigidity theorem ($\dim_{\F_p}(K) \le 2$ for every prime $p$) implying full slice rank $\srank(T_5) = n$ for every binary linear-mask $5$-row MR code in every cyclic row ordering, contrasted with $U_6$'s sublinear collapse $\srank(T_6) = o(n)$, while isolating the sharpness of both support hypotheses via $S_5$ (omitting one forbidden $4$-cycle partition) and a rank-$2$ tensor $T_{\mathrm{bomb}}$ (keeping all $26$ forbidden partitions while dropping partial-Latin).

Finally, Section~\ref{sec:hge2} establishes unconditional, characteristic-free super-linear lower bounds for $h \ge 2$ together with structural method barriers:
\begin{itemize}\itemsep1pt
\item an all-arcs direction-matching inequality for every $m \ge 3$ yielding $q(m, n, 1, 1, 2) \ge 2^{-1/3} n^{4/3} + \frac{2}{3} n + \frac{2 + 3\kappa_m}{18 \cdot 2^{-1/3}} n^{2/3} - O_m(n^{1/3})$ ($\kappa_m := \binom{m}{2}/\lfloor m/2 \rfloor$, strictly improving the $n^{2/3}$ term over plain row-shortening for $m \ge 5$, since $\kappa_4 = \kappa_3 = 3$, and polynomially separating $h = 2$ MR grid codes from $h = 2$ MR-LRCs, which admit $O(n)$ constructions~\cite{GGY2020}; Theorem~\ref{thm:h2-3n});
\item $q(m, n, 1, 1, h) = \Omega_{m,h}(n^{2 - 2/\min(m, h+1)})$ for all $m \ge 3$, $h \ge 2$ (Theorem~\ref{thm:hge2-general}), accompanied by a multi-cycle Betti obstruction for anchored private-column unions and an exact $n^{4/3}$ exponent ceiling for the natural point-flat Expander Mixing Lemma cardinality model on $m = 3$ rows for all $h \ge 2$ (Proposition~\ref{prop:eml-barrier});
\item a row-saving reduction $q(m, n, 1, 1, h) \ge q(m-1, n-h+h'-1, 1, 1, h')$ improving the monotonicity reduction of~\cite{BDG2025} (Theorem~26) by one row and implying $q(5, n, 1, 1, h) = \Omega_h(n^2)$ for every fixed $h \ge 3$ (Lemma~\ref{lem:row-saving});
\item an \textbf{Unbalanced Hypertree Lower Bound (Theorem~\ref{thm:hypertree})} proving via asymmetric hyperplane Cauchy--Schwarz that $q(m, n, 1, 1, h) = \Omega_{m,h}(n^{(k_{h-1}+k_h)/2})$ whenever $1 + \sum_{t=1}^h (k_t - 1) \le m$ ($h - 1 \ge k_1 \ge \dots \ge k_h \ge 2$). This yields a self-contained reproof of~\cite[Theorem~22]{BDG2025}, breaks one row below $(h - 1)^2$ by $+1/2$ ($q((h - 1)^2 - 1, n, 1, 1, h) = \Omega_h(n^{h - 3/2})$ for all $h \ge 4$), and combined with Lemma~\ref{lem:row-saving} strictly improves prior bounds by $+1/2$ across the infinite families $(k^2 - 1, k + 1)$ and $(k^2, h \ge k + 2)$ for all $k \ge 3$ (e.g., $(8, 4)$ and $(9, h \ge 5)$ jump from $n^2$ to $n^{5/2}$), accompanied by a $\PG(3, q)$ tightness construction showing $(k_{h-1}+k_h)/2$ is sharp at the abstract projective-transversal level; and
\item a conditional host-counting remark showing that if the off-diagonal sumset $P_A$ is hosted inside a Denniston maximal $(0, d)$-arc missed by all $A$-secants in characteristic~$2$, then $q \ge (n - 1)\sqrt{n}$ (Remark~\ref{rem:max-arc}).
\end{itemize}

\subsection{Prior Art and Proof Techniques}

\begin{figure}[t]
\centering
\includegraphics[width=\linewidth]{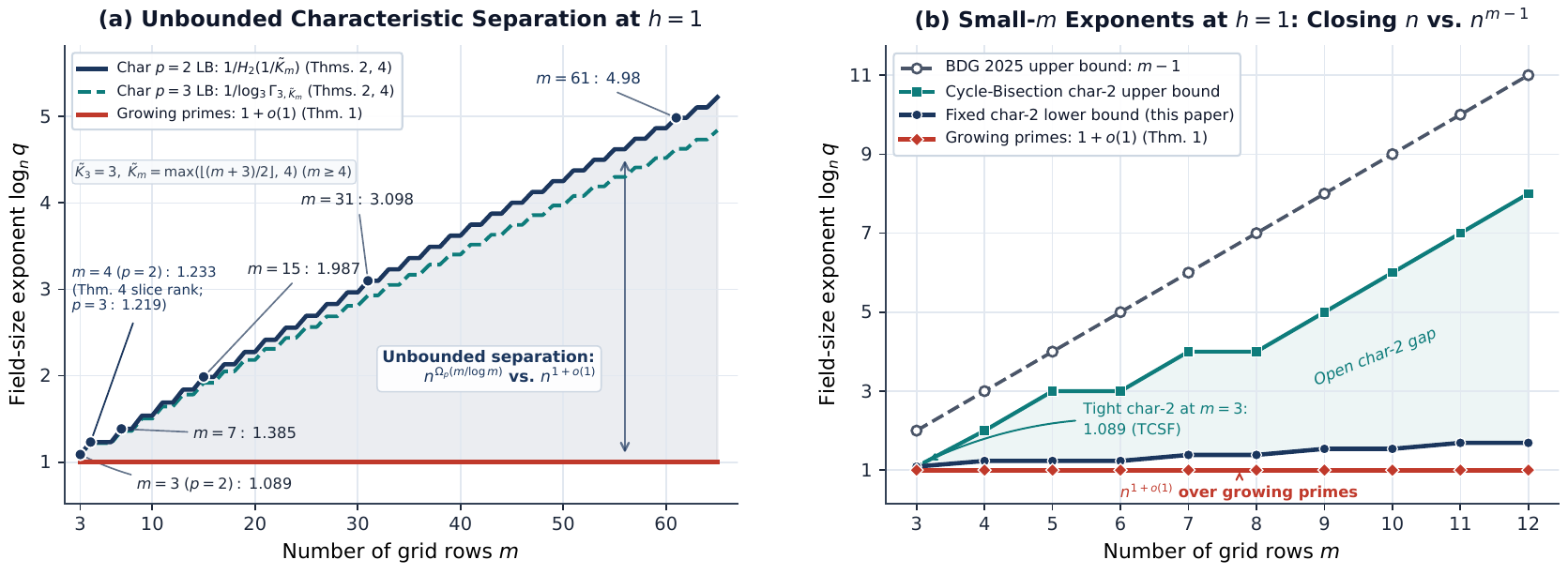}
\caption{Unbounded characteristic gap at $h = 1$. (a)~Comparison of the growing-prime near-linear exponent $1 + o(1)$ (Theorem~\ref{thm:near-linear}) against our fixed-characteristic lower bounds for $p = 2$ and $p = 3$ (Theorem~\ref{thm:unbounded-sep} with $K_m = \lfloor (m + 3)/2 \rfloor$, upgraded at $m = 4$ to $\tilde{K}_4 = 4$ by Theorem~\ref{thm:four-row}, giving $1/H_2(1/4) \approx 1.2326$ in characteristic~$2$ and $1/\log_3 \Gamma_{3,4} \approx 1.2190$ in characteristic~$3$). (b)~Small-$m$ exponent landscape ($3 \le m \le 12$), contrasting the binary-encoding $N^{m-1}$ upper bound of~\cite{BDG2025} (Theorem~13) and the cycle-bisection characteristic-$2$ upper bounds of companion work~\cite{Kurz2026Char2} against Theorem~\ref{thm:near-linear}'s near-linear $1 + o(1)$ exponent over growing primes and our fixed-characteristic-$2$ lower bounds (Theorems~\ref{thm:unbounded-sep} and~\ref{thm:four-row}).}
\label{fig:char-gap}
\end{figure}

\paragraph{Growing-prime upper bound (Section~\ref{sec:near-linear}).}
For $a = 1$, a rank-one parity $\Lambda_{r, j} = b_r x_j \pmod p$ reduces the MR simple-cycle condition to choosing distinct integers $R = \{b_1, \dots, b_m\}$ and a set $X \subset \Z$ of size $n$ in which every cyclic alternating equation $\sum_{\ell=1}^k (b_{r_\ell} - b_{r_{\ell-1}}) x_\ell = 0$ has only constant solutions, which is the integer $R$-solution-free condition from separating hash families~\cite{ShangguanGe2016,WeiZhangGe2023,WeiGe2026}. Here we generalize this to arbitrary local column parities $T_{m\times n}(a, 1, 1)$ ($m \ge a + 2$) via a Full-Rank Circuit Lemma (showing every minimal circuit matrix $Y$ satisfies $\operatorname{rowspan}(Y_{[a:m]}) = \mathbf{1}_{k'}^\perp$), recovering a single-Behrend-sphere $\exp(O_a(\sqrt{\log n}))$ bound at $m = a + 2$ and replacing iterated towers by elementary CRT single-step digit lifting across pairwise coprime moduli $B_s = s(M!\,K) + 1$, which collapses the subpolynomial rate uniformly to $n \exp(O_{m,a}((\log n)^{2/3}))$ for all $m \ge a + 3$ (resolving~\cite{BDG2025,BG2026} for $a = 1$ and extending the unbounded gap to all $a \ge 1$).

\paragraph{Unbounded fixed-characteristic lower bound (Section~\ref{sec:unbounded-sep}).}
Characteristic-free Birkhoff-graph bounds~\cite{KLR2017,CJ2022} restrict an $m \times n$ grid to an $m \times m$ square and therefore yield only constant bounds in $n$ when $m$ is fixed. To capture the dependence on fixed characteristic $p$, we build on the group-ring augmentation-ideal lineage of Olson~\cite{Olson1969} (augmentation-ideal nilpotence in $\F_p[G]$) and Petrov~\cite{Petrov2016} (field group algebras $\F_p[G]$), lifting the additive group $G = \F_p^d$ to the modular prime-power group algebra $R[G]$ over $R = \Z / p^s \Z$ with $s = 1 + v_p(m!\,D!)$. Working modulo $p^s$ retains an augmentation nilpotence threshold $I^{(p-1)(d + s - 1) + 1} = 0$ whose shift $s - 1$ is constant for fixed $p, m$, while allowing us to symmetrize the MR path and cycle identities over all of $S_m$ without annihilating the constant term $m!$ when $p \mid m!$. Counting linear-forest shapes in directed paths $P_k$ and directed cycles $C_k$ produces two integer polynomials $P(k), C(k)$ of degree at most $D - 1$ whose difference $Q(k) = C(k) - P(k - 1)$ drops degree to $D - 2$, forcing $D!\,m! = C(0) \equiv 0 \pmod{p^s}$, a contradiction.

\paragraph{Four-row support-sensitive slice rank (Section~\ref{sec:four-row}).}
For $m = 4$, an MR labeling need not yield a diagonal $4$-tensor: the explicit characteristic-$2$ construction with rows $0, (x,0), (0,x), (x,x)$ (giving $q < 4n^2$~\cite{Kurz2026Char2}) produces the four-row cycle indicator tensor $T_4(i, j, k, l) = \delta_{i, k} \delta_{j, l}$, which has $n^2$ nonzero entries $(i, j, i, j)$ and partition rank~$1$. Consequently, neither diagonal slice rank~\cite{SawinTao2016} nor Naslund's partition-rank distinctness method~\cite{Naslund2020} applies directly, and Sauermann's distinct-variables theorem~\cite{Sauermann2023} requires a single common set rather than four column-coupled row-difference images. For $m = 4$, Lemma~\ref{lem:coupled-srank} proves a dedicated opposite-index partial-matching $4$-tensor bound $\srank(T) \ge n / 8$ via four coupled Bernoulli-$(1/8)$ random supports, upgrading $K_4 = 3$ to $4$ for $T_{4\times n}(1, 1, 1)$. Proposition~\ref{prop:t5-t6-dichotomy} contrasts $m = 5$ (where the linear-mask prefix $U_5$ retains exact full slice rank $\srank(T_5) = n$, yet an artificial $5$-tensor $S_5$ with $\srank(S_5) = o(n)$ shows shorter-cycle constraints are essential) with $m = 6$ (where the explicit MR code $U_6$ already has sublinear slice rank $O(n^{H_2(1/3)}/\sqrt{\log n}) = o(n)$).

Table~\ref{tab:bdg} compares our results against Brakensiek, Dhar, and Gopi~\cite[Table~I]{BDG2025}, and Figure~\ref{fig:char-gap} illustrates the unbounded $h = 1$ characteristic separation across rows~$m$ together with the small-$m$ exponent gap between growing primes and characteristic~$2$.

\begin{table}[htbp]
\centering
\scriptsize
\setlength{\tabcolsep}{3.5pt}
\begin{tabularx}{\linewidth}{@{}>{\raggedright\arraybackslash}p{2.25cm}>{\raggedright\arraybackslash}p{2.60cm}>{\raggedright\arraybackslash}p{3.05cm}>{\raggedright\arraybackslash}p{2.95cm}L@{}}
\toprule
Regime $(m, h)$ & BDG~\cite{BDG2025} Upper Bound & This Paper Upper Bound & BDG~\cite{BDG2025} Uncond.\ LB & This Paper Uncond.\ LB \\
\midrule
$m = 3$, $h = 1$ & $n^{1+o(1)}$ (growing odd primes); $N^2$ (char~$2$; Thm.~13) & $n^{1+o(1)}$ (prime, Thm.~\ref{thm:near-linear}) & $\Omega(n)$ & Fixed $p$: $\Omega_p(n^{1/\log_p \Gamma_{p,3}})$ (Thm.~\ref{thm:unbounded-sep}; exact char~$2$: $n^{1/H_2(1/3)+o(1)}$, $1/H_2(1/3) \approx 1.0890$) \\
\addlinespace[2pt]
$m = 4$, $h = 1$ & $N^3$ (binary-enc.; Thm.~13) & $n^{1+o(1)}$ (prime, Thm.~\ref{thm:near-linear}) & $\Omega(n)$ & Char~$2$: $\Omega((n\sqrt{\log n})^{1/H_2(1/4)})$ ($1/H_2(1/4) \approx 1.2326$, Thm.~\ref{thm:four-row}); fixed $p$: $\Omega_p(n^{1/\log_p \Gamma_{p,4}})$ \\
\addlinespace[2pt]
Fixed $m \ge 5$, $h = 1$ & $N^{m-1}$ (binary-enc.; Thm.~13) & $n^{1+o(1)}$ (prime, Thm.~\ref{thm:near-linear}) & $\Omega(n)$ & Fixed $p$: $\Omega_{p,m}(n^{1/\log_p \Gamma_{p,K_m}}) = \Omega_{p,m}(n^{\Omega_p(m/\log m)})$ (Thm.~\ref{thm:unbounded-sep}) \\
\addlinespace[2pt]
$m \ge 3$, $h = 2$ & $O((mn)^m)$ (general $h$; Thm.~16) & -- & $\Omega(n)$ (monot.; Cor.~28) & $q \ge 2^{-1/3} n^{4/3} + \frac{2}{3}n + \frac{2+3\kappa_m}{18\cdot 2^{-1/3}} n^{2/3} - O_m(n^{1/3})$, all chars (Thm.~\ref{thm:h2-3n}) \\
\addlinespace[2pt]
$m = 3$, $h \ge 3$ & $O((3n)^{h+1})$ (Thm.~16) & -- & $\Omega(n)$ (Cor.~28) & $\Omega_h(n^{4/3})$, all chars (Thm.~\ref{thm:hge2-general}) \\
\addlinespace[2pt]
$m = 4$, $h = 3$ & $O((4n)^5)$ (Thm.~16) & -- & $\Omega(n^2)$ (BDG $n^{h-1}$ LB; Thm.~22) & $\Omega(n^{3/2})$ (Thm.~\ref{thm:hge2-general}; BDG Thm.~22 stronger) \\
\addlinespace[2pt]
$m = 4$, $h \ge 4$ & $O((4n)^{h+2})$ (Thm.~16) & -- & $\Omega(n)$ (Cor.~28) & $\Omega_h(n^{3/2})$, all chars (Thm.~\ref{thm:hge2-general}) \\
\addlinespace[2pt]
$m = 5$, $h \ge 3$ & $O((5n)^{h+3})$ (Thm.~16) & -- & $\Omega(n^2)$ at $h{=}3$ (Thm.~22); $\Omega(n)$ at $h{\ge}4$ (Cor.~28) & $\Omega_h(n^2)$ for all $h \ge 3$ (Lem.~\ref{lem:row-saving} + BDG Thm.~22) \\
\addlinespace[2pt]
$m \ge 6$, $h \ge 3$ & $O((mn)^{m+h-2})$ (Thm.~16) & -- & $\Omega(n^{h-1})$ if $m{\ge}(h{-}1)^2$ (Thm.~22); $\Omega(n^{\min(\lfloor\sqrt{m-2}\rfloor, h-1)})$ (Cor.~28) & $\Omega_{m,h}(n^{\min(\lfloor\sqrt{m-1}\rfloor, h-1)})$ (Lem.~\ref{lem:row-saving}) plus Unbalanced Hypertree (Thm.~\ref{thm:hypertree}): $\Omega_h(n^{h-3/2})$ at $m=(h{-}1)^2{-}1$ ($h\ge 4$), beating BDG by $+1/2$ on $(k^2{-}1, k{+}1)$ and $(k^2, h{\ge}k{+}2)$ (e.g., $(8,4)$ and $(9,h{\ge}5)$ jump $n^2 \to n^{5/2}$) \\
\addlinespace[2pt]
General $T_{m\times n}(a,1,1)$ & $O((mn)^{m-a+1})$ & $n\exp(O_{m,a}((\log n)^{2/3}))$ ($m{\ge}a{+}3$; $\sqrt{\log n}$ at $m{=}a{+}2$, Thm.~\ref{thm:near-linear}) & $\Omega(n)$ & Fixed $p$: $\Omega_{p,m,a,b}(n^{1/\log_p \Gamma_{p, K_{m-a+1}}})$ for all $T_{m\times n}(a,b,1)$ (Prop.~\ref{prop:puncturing} + Thms.~\ref{thm:unbounded-sep}, \ref{thm:four-row}) \\
\bottomrule
\end{tabularx}
\caption{Comparison with Brakensiek, Dhar, and Gopi~\cite{BDG2025} ($N = 2^{\lceil \log_2 n \rceil}$; all theorem and corollary numbers follow \texttt{arXiv:2509.15013v2}). The Gabidulin lower bound of~\cite{BDG2025} (Theorem~19, $\binom{n}{\lceil h/2 \rceil}$) applies only to Gabidulin constructions and is omitted from the unconditional lower-bound column. Companion work~\cite{Kurz2026Char2} develops explicit characteristic-$2$ upper bounds for both $h = 1$ and $h \ge 2$.}
\label{tab:bdg}
\end{table}

\section{Preliminaries and Tensor-Product Grid Normalization}
\label{sec:prelim}

Let $\F_q$ be a finite field of characteristic $p$ ($q = p^d$). Under the standard \emph{tensor-product $(1, 1)$ grid topology} $T_{m\times n}(1, 1, h)$ of Gopalan et al.~\cite{Gopalan2017} and Brakensiek, Dhar, and Gopi~\cite{BDG2025}, codewords are arrays $Y = (y_{i,j}) \in \F_q^{m\times n}$ satisfying $m$ row parity checks $\sum_{j=0}^{n-1} \beta_j y_{i,j} = 0$ ($0 \le i < m$), $n$ column parity checks $\sum_{i=0}^{m-1} \alpha_i y_{i,j} = 0$ ($0 \le j < n$), and $h$ global linear parity checks $\sum_{i,j} \tilde{\Lambda}^{(r)}_{i,j} y_{i,j} = 0$ ($0 \le r < h$), where $\alpha_i, \beta_j \in \F_q^\times$ depend only on the row index $i$ and column index $j$, respectively.

Because the local checks have tensor-product structure, the invertible diagonal rescaling $x_{i,j} := \alpha_i \beta_j y_{i,j}$ normalizes all local row and column checks to all-ones sums ($\sum_j x_{i,j} = 0$ and $\sum_i x_{i,j} = 0$) without altering erasure recoverability, transforming each global parity matrix into $\Lambda^{(r)}_{i,j} := \tilde{\Lambda}^{(r)}_{i,j} / (\alpha_i \beta_j)$. Moreover, adding any additive row-and-column gauge shift $u_i + v_j$ to $\Lambda^{(r)}_{i,j}$ adds a linear combination of the local row and column checks and therefore leaves the code unchanged; in particular, any single row (and column) of $\Lambda^{(r)}$ may be gauge-normalized to zero. (If one instead permitted arbitrary non-rank-one local weights $(a_{i,j}, b_{i,j})$ where $a_{i,j}/b_{i,j}$ does not have rank~$1$, local checks alone could correct some $4$-cycles, defining a different topology outside $T_{m\times n}(1, 1, h)$.)

Let $H_{\mathrm{grid}} \in \F_q^{(m + n - 1) \times (mn)}$ denote the incidence matrix of the complete bipartite graph $K_{m,n}$ (dropping the redundant last column check), and let $H \in \F_q^{(m + n - 1 + h)\times(mn)}$ stack $H_{\mathrm{grid}}$ above the $h$ flattened layers $\Lambda^{(0)}, \dots, \Lambda^{(h-1)}$. Viewing an erasure pattern $E \subseteq [m] \times [n]$ as a subgraph of $K_{m,n}$ with edge set $E$, incident vertex set $V(E)$, and $\kappa(E)$ connected components, let $\beta_1(E) := |E| - |V(E)| + \kappa(E)$ be its first Betti number (cycle rank). By Gopalan et al.~\cite{Gopalan2017} (formulated in characteristic~$2$ and extended to general abelian-group circulations and arbitrary fields in~\cite{KLR2017}), $E$ is generically recoverable iff every subgraph $E' \subseteq E$ satisfies $\beta_1(E') \le h$; by monotonicity of $\beta_1$ and leaf peeling, a code is MR for $T_{m\times n}(1, 1, h)$ iff for every $2$-core $E \subseteq K_{m,n}$ with $1 \le \beta_1(E) \le h$, the global parity map $\Lambda : \ker_{\F_q}(H_{\mathrm{grid}}|_E) \to \F_q^h$ is injective.

Because $K_{m,n}$ is bipartite, $H_{\mathrm{grid}}$ is totally unimodular over every field $\F_q$: $\ker_{\F_q}(H_{\mathrm{grid}}|_E)$ has dimension $\beta_1(E)$ and is spanned by signed simple-cycle vectors in $\{-1, 0, +1\}^E$. In particular, for $h = 1$, a matrix $\Lambda \in \F_q^{m\times n}$ defines an MR code for $T_{m\times n}(1, 1, 1)$ over $\F_q$ if and only if for every integer $2 \le k \le \min(m, n)$, every sequence of $k$ distinct rows $r_1, \dots, r_k \in [m]$ ($r_{k+1} := r_1$), and every sequence of $k$ distinct columns $j_1, \dots, j_k \in [n]$,
\begin{equation}
\label{eq:h1-cycle}
\sum_{\ell=1}^{k} \bigl(\Lambda_{r_\ell, j_\ell} - \Lambda_{r_{\ell+1}, j_\ell}\bigr) \neq 0 \quad \text{in } \F_q.
\end{equation}

\section{Uniform Near-Linear Prime-Field Bounds for \texorpdfstring{$T_{m\times n}(a, 1, 1)$}{T\_\{mxn\}(a, 1, 1)}}
\label{sec:near-linear}

Following Gopalan et al.~\cite{Gopalan2017}, let $T_{m\times n}(a, b, h)$ denote the tensor-product $m \times n$ grid topology with $a$ MDS local parity checks per column of length $m$ (check matrix $H_{\mathrm{col}} \in \F_q^{a \times m}$), $b$ MDS local parity checks per row of length $n$ ($H_{\mathrm{row}} \in \F_q^{b \times n}$), and $h$ global linear parity checks; let $q(m, n, a, b, h)$ (resp.\ $q_p(m, n, a, b, h)$) be the minimum field size over all finite fields (resp.\ characteristic-$p$ fields). Our first main theorem settles $q(m, n, a, 1, 1) = n^{1+o(1)}$ for \emph{every fixed} $a \ge 1$ and $m \ge a + 2$, collapsing the subpolynomial rate uniformly to $(\log n)^{2/3}$ for all $m \ge a + 3$ (in particular for $T_{m\times n}(1, 1, 1)$ at all $m \ge 4$, resolving~\cite{BDG2025,BG2026}) via a Full-Rank Circuit Lemma and PNT-free CRT single-step digit lifting.

\begin{theorem}[Uniform Near-Linear $h = 1$ Upper Bound for All $T_{m\times n}(a, 1, 1)$]
\label{thm:near-linear}
For every fixed pair of integers $a \ge 1$ and $m \ge a + 2$, and all $n \ge 2$:
\begin{enumerate}\itemsep1pt
\item At $m = a + 2$ (single Behrend sphere; generalizing~\cite[Theorem~17]{BDG2025} from $a = 1$ to all $a \ge 1$),
\[
n \le q(a + 2, n, a, 1, 1) \le n \exp\!\Bigl(O_a\bigl(\sqrt{\log n}\bigr)\Bigr) = n^{1+o(1)}.
\]
\item For every fixed $m \ge a + 3$ (PNT-free CRT single-step digit lifting),
\[
n \le q(m, n, a, 1, 1) \le n \exp\!\Bigl(O_{m,a}\bigl((\log n)^{2/3}\bigr)\Bigr) = n^{1+o(1)}.
\]
\end{enumerate}
Both upper bounds are achieved over growing prime fields $\F_p$ using a fixed integer MDS column-check matrix $H_{\mathrm{col}}^* \in \Z^{a\times m}$, all-ones row checks, and a rank-one global parity matrix $\Lambda_{i, j} = c_i x_j \pmod p$.
\end{theorem}

When $a = 1$, $\Lambda_{r, j} = c_r x_j \pmod p$ reduces the simple-cycle condition~\eqref{eq:h1-cycle} to integer $R$-solution-free sets from separating hash families~\cite{ShangguanGe2016,WeiZhangGe2023,WeiGe2026}. To extend this uniformly to arbitrary $a \ge 1$ and replace iterated towers by single-step digit lifting, we use two short lemmas.

\begin{lemma}[Full-Rank Circuit Lemma]
\label{lem:full-rank-circuit}
Let $H_{\mathrm{col}}^* \in \mathbb{Q}^{a\times m}$ be an MDS matrix ($1 \le a < m$), and let $Y \in \mathbb{Q}^{m\times k'}$ ($k' \ge 2$) be a minimal-support nonzero local codeword of $T_{m\times k'}(a, 1, 0)$ (so $H_{\mathrm{col}}^* Y = 0$, $Y \mathbf{1}_{k'} = \mathbf{0}$, every column of $Y$ is nonzero, and $\dim_{\mathbb{Q}} \ker(H_{\mathrm{local}}|_{\operatorname{supp}(Y)}) = 1$). Then
\[
\operatorname{rowspan}_{\mathbb{Q}}(Y) = \operatorname{rowspan}_{\mathbb{Q}}(Y_{[a:m]}) = \mathbf{1}_{k'}^\perp \subset \mathbb{Q}^{k'},
\]
where $Y_{[a:m]} \in \mathbb{Q}^{(m-a)\times k'}$ consists of the last $m - a$ rows of $Y$.
\end{lemma}

\begin{proof}
Since $Y \mathbf{1}_{k'} = \mathbf{0}$, we have $\operatorname{rowspan}(Y) \subseteq \mathbf{1}_{k'}^\perp$. Conversely, suppose $v = (v_1, \dots, v_{k'})^\top \in \ker(Y)$. Define $\widetilde{Y} \in \mathbb{Q}^{m\times k'}$ by scaling each column $\ell$ by $v_\ell$: $\widetilde{Y}_{i, \ell} := v_\ell Y_{i, \ell}$. Then every column of $\widetilde{Y}$ remains in $\ker(H_{\mathrm{col}}^*)$, every row sum of $\widetilde{Y}$ equals $(Yv)_i = 0$, and $\operatorname{supp}(\widetilde{Y}) \subseteq \operatorname{supp}(Y)$. Because $\dim \ker(H_{\mathrm{local}}|_{\operatorname{supp}(Y)}) = 1$, there exists $\lambda \in \mathbb{Q}$ with $\widetilde{Y} = \lambda Y$; since every column of $Y$ is nonzero, $v_\ell = \lambda$ for all $\ell$, i.e., $\ker(Y) = \operatorname{span}(\mathbf{1}_{k'})$ and $\operatorname{rowspan}(Y) = \mathbf{1}_{k'}^\perp$. Finally, since the first $a$ columns of $H_{\mathrm{col}}^*$ are invertible (MDS), the first $a$ rows of $Y$ are linear combinations of $Y_{[a:m]}$, giving $\operatorname{rowspan}(Y_{[a:m]}) = \operatorname{rowspan}(Y) = \mathbf{1}_{k'}^\perp$.
\end{proof}

\begin{lemma}[Digit-Lifting Lemma]
\label{lem:digit-lift}
Let $B \ge 2$ be an integer, and let $F(x_1, \dots, x_k) = \sum_{i=1}^k a_i x_i$ and $G(x_1, \dots, x_k) = \sum_{i=1}^k a'_i x_i$ be translation-invariant integer linear forms ($\sum_i a_i = \sum_i a'_i = 0$) satisfying $a_i \equiv a'_i \pmod B$ for every $i$. Suppose $D \subseteq \{0, 1, \dots, B - 1\}$ satisfies:
\begin{enumerate}\itemsep1pt
\item every solution of $G(d_1, \dots, d_k) = 0$ in $D^k$ is constant; and
\item $|G(d)| < B$ for every $d \in D^k$.
\end{enumerate}
Then for every integer $L \ge 1$, every solution of $F = 0$ in $(D^{[L]}_B)^k$ is constant, where $D^{[L]}_B := \{\sum_{u=0}^{L-1} d_u B^u : d_u \in D\}$.
\end{lemma}

\begin{proof}
We induct on $L$. Write $x_i = d_{i,0} + B y_i$ with $d_{i,0} \in D$ and $y_i \in D^{[L-1]}_B$. Reducing $F(x) = 0$ modulo $B$ yields $G(d_{1,0}, \dots, d_{k,0}) \equiv F(d_{1,0}, \dots, d_{k,0}) \equiv 0 \pmod B$. Condition~(2) forces $G(d_{1,0}, \dots, d_{k,0}) = 0$ over $\Z$, and condition~(1) forces $d_{1,0} = \dots = d_{k,0} =: c$. Subtracting $c$ from every variable preserves $F(x) = 0$ by translation invariance, giving $B \cdot F(y) = 0$, hence $F(y) = 0$. By induction $y_1 = \dots = y_k$, so $x_1 = \dots = x_k$.
\end{proof}

\begin{proof}[Proof of Theorem~\ref{thm:near-linear}]
The lower bound $q \ge n$ follows immediately from Proposition~\ref{prop:puncturing} (proved independently below): $q(m, n, a, 1, 1) \ge q(m - a + 1, n, 1, 1, 1) \ge n$.

\medskip\noindent\textbf{Step 1 (Core column bound and fixed integer MDS check matrix $H_{\mathrm{col}}^*$).}
For any MDS $H_{\mathrm{col}} \in \F_q^{a\times m}$ and all-ones row checks, every row with $1$ erasure and every column with $\le a$ erasures is locally recoverable; peeling them leaves a $(2, a + 1)$-core $E_{\mathrm{core}}$ on $k$ active columns with $|E_{\mathrm{core}}| \ge (a + 1)k$. Since $\rank(H_{\mathrm{local}}|_{[m]\times[k]}) = a k + m - a$, any generically recoverable pattern ($h = 1$, local nullity $\le 1$) satisfies $1 \ge |E_{\mathrm{core}}| - (ak + m - a) \ge k - (m - a)$, forcing
\[
k \le m - a + 1.
\]
Hence only finitely many ($O_{m,a}(1)$) core patterns exist on $[m] \times [k]$ ($2 \le k \le m - a + 1$). Form the nonzero integer polynomial $P(H_{\mathrm{col}}) \in \Z[H_{\mathrm{col}}]$ equal to the product of all $\binom{m}{a}$ $a \times a$ minors of $H_{\mathrm{col}}$ and one generically nonzero maximal minor of $H_{\mathrm{local}}|_{E}$ for every generically recoverable core $E$. Choose a single fixed integer matrix $H_{\mathrm{col}}^* \in \Z^{a\times m}$ with $P(H_{\mathrm{col}}^*) \neq 0$. Over $\mathbb{Q}$, every nullity-$1$ core $E$ has a unique (up to sign) primitive integer minimal-support circuit matrix $Y^{(s)} \in \Z^{m \times k_s}$ ($2 \le k_s \le m - a + 1$, $s = 1, \dots, M = O_{m,a}(1)$); let $P_0(m, a)$ be $|P(H_{\mathrm{col}}^*)|$ multiplied by the product of one nonzero entry of each $Y^{(s)}$. Then for every prime $p > P_0(m, a)$, $H_{\mathrm{col}}^* \bmod p$ is MDS, every generically recoverable core has the exact same local nullity ($\le 1$) over $\F_p$ as over $\mathbb{Q}$, and MR for $T_{m\times n}(a, 1, 1)$ over $\F_p$ with $\Lambda_{i, j} = c_i x_j \pmod p$ reduces to ensuring that for every circuit $Y^{(s)}$ ($1 \le s \le M$) and every $k_s$-tuple of distinct columns $(j_1, \dots, j_{k_s})$,
\begin{equation}
\label{eq:a11-circuit}
\sum_{\ell=1}^{k_s} \bigl(c^\top Y^{(s)}_{\cdot, \ell}\bigr)\, x_{j_\ell} \not\equiv 0 \pmod p.
\end{equation}
Note that $\sum_{\ell=1}^{k_s} c^\top Y^{(s)}_{\cdot, \ell} = c^\top (Y^{(s)} \mathbf{1}_{k_s}) = 0$, so every circuit form is translation-invariant. Set $c_1 = \dots = c_a = 0$, so $c^\top Y^{(s)}_{\cdot, \ell} = c_{[a:m]}^\top Y^{(s)}_{[a:m], \ell}$.

\medskip\noindent\textbf{Step 2 (Case $m = a + 2$: single Behrend sphere).}
Here $k_s \in \{2, 3\}$ for all $s \in [M]$. By Lemma~\ref{lem:full-rank-circuit}, for every $s \in [M]$ and every $\ell \in [k_s]$, the column $Y^{(s)}_{[a:m], \ell}$ is nonzero (otherwise $\operatorname{rowspan}(Y^{(s)}_{[a:m]})$ would vanish at coordinate $\ell$, contradicting $\mathbf{1}_{k_s}^\perp$ since $k_s \ge 2$). Choose a single fixed integer vector $c_{[a:m]} \in \Z^2$ avoiding the finitely many lines $c_{[a:m]}^\top Y^{(s)}_{[a:m], \ell} = 0$, so every circuit form $F_s(x) = \sum_{\ell=1}^{k_s} \alpha_{s,\ell} x_\ell$ has $\sum_\ell \alpha_{s,\ell} = 0$ and all $\alpha_{s,\ell} \in \Z \setminus \{0\}$ bounded by $C_a = O_a(1)$. Every $k_s = 3$ form has two coefficients of one sign and one of the opposite sign (a weighted average). For large $N_0$, set dimension $d_B := \lfloor \sqrt{\log_2 N_0} \rfloor$, radix $R := \lfloor N_0^{1/d_B} \rfloor$, and coordinate bound $w := \lfloor R / (4 C_a) \rfloor \ge 1$. Taking the largest squared-norm sphere in $\{0, \dots, w - 1\}^{d_B}$ and encoding its vectors in base $R$ produces $X \subset [0, R^{d_B}) \subseteq [0, N_0)$ of size $|X| \ge w^{d_B} / (1 + d_B w^2) = N_0 \exp(-O_a(\sqrt{\log N_0}))$ that is carry-free in base $R$ and hence kills all nonconstant integer solutions of every $k_s = 3$ circuit simultaneously. Picking a Bertrand prime $p \in (\max(P_0, 6 C_a N_0), 2\max(P_0, 6 C_a N_0))$ kills all $k_s = 2$ circuits (by distinctness of $X \bmod p$ and $\alpha_{s,1} \not\equiv 0 \pmod p$) and all $k_s = 3$ circuits, proving Part~(1).

\medskip\noindent\textbf{Step 3 (Case $m \ge a + 3$: PNT-free CRT single-step digit lifting).}
Enumerate all $M = O_{m,a}(1)$ minimal circuit types $Y^{(1)}, \dots, Y^{(M)}$ ($k_s \in \{2, \dots, m - a + 1\}$, including all $k_s = 2$ circuits). By Lemma~\ref{lem:full-rank-circuit}, $\operatorname{rowspan}_{\mathbb{Q}}(Y^{(s)}_{[a:m]}) = \mathbf{1}_{k_s}^\perp$ for every $s \in [M]$; clearing denominators yields fixed integer vectors $c^{(s)} \in \Z^{m-a}$ and integers $A_s \in \Z_{\ge 1}$ such that
\[
(c^{(s)})^\top Y^{(s)}_{[a:m]} = \bigl(A_s, \dots, A_s, -(k_s - 1) A_s\bigr) \in \Z^{k_s},
\]
defining the weighted-average base form $G_s(x) := A_s\bigl(\sum_{\ell=1}^{k_s - 1} x_\ell - (k_s - 1) x_{k_s}\bigr)$ (and $G_s(x) = A_s(x_1 - x_2)$ when $k_s = 2$). Set $D_{\max} := \max_s (k_s - 1) A_s = O_{m,a}(1)$ and $C_Y := \max_s \|Y^{(s)}\|_1 = O_{m,a}(1)$.

Let $t \ge t_0(m, a)$ be a sufficiently large integer parameter (so $2^t > 8 D_{\max}$ and $K := 2^{t^2} > D_{\max}$). Set $L := t$ and define $M$ integer moduli without invoking any prime-distribution theorem:
\[
B_s := s \cdot (M!\, K) + 1 \qquad (s = 1, \dots, M).
\]
These moduli are pairwise coprime: if a prime $q$ divided both $B_i$ and $B_j$ ($1 \le i < j \le M$), then $q \mid (B_j - B_i) = (j - i) M!\, K$; since $1 \le j - i < M$ divides $M!$, this gives $q \mid M!\, K$, contradicting $B_i \equiv 1 \pmod{M!\, K}$. By the Chinese Remainder Theorem, there exists a unique integer vector $c_{[a:m]} \in [0, P_B)^{m-a}$ ($P_B := \prod_{s=1}^M B_s \le (M \cdot M!\, K + 1)^M = 2^{M t^2 + O_{m,a}(1)}$) satisfying $c_{[a:m]} \equiv c^{(s)} \pmod{B_s}$ for all $s \in [M]$. Hence every circuit form $F_s(x) := \sum_{\ell=1}^{k_s} (c_{[a:m]}^\top Y^{(s)}_{[a:m], \ell}) x_\ell$ is coefficient-wise congruent to $G_s(x)$ modulo $B_s$.

Set $N_0 := B_M^L$, so $\log_2 N_0 = t \log_2(M \cdot M!\, 2^{t^2} + 1) = t^3 + O_{m,a}(t)$. For each circuit $s \in [M]$ with $k_s \ge 3$, construct a Behrend digit set $D_s \subset [0, B_s / (2 D_{\max}))$ as follows: set radix $R_s := \lfloor (B_s / (2 D_{\max}))^{1/t} \rfloor$ and coordinate bound $w_s := \lfloor R_s / (2 D_{\max}) \rfloor \ge 1$. The squared Euclidean norms of vectors in $\{0, \dots, w_s - 1\}^t$ take at most $1 + t w_s^2$ values, so by pigeonhole some sphere contains at least $w_s^t / (1 + t w_s^2)$ vectors; interpreting them as base-$R_s$ integers yields $D_s \subset [0, R_s^t) \subseteq [0, B_s / (2 D_{\max}))$. Since $w_s = \Theta_{m,a}(B_s^{1/t}) = \Theta_{m,a}(2^t)$, we have $|D_s| \ge B_s \cdot 2^{-O_{m,a}(t)}$. Every $d \in D_s^{k_s}$ satisfies $|G_s(d)| < D_{\max} \cdot (B_s / (2 D_{\max})) = B_s / 2 < B_s$, and inside each base-$R_s$ digit both $A_s \sum_{\ell < k_s} z_\ell$ and $A_s(k_s - 1) z_{k_s}$ lie in $[0, R_s / 2)$ (carry-free), so strict convexity of $\|\cdot\|_2^2$ forces every solution of $G_s = 0$ in $D_s^{k_s}$ to be constant.

Applying Lemma~\ref{lem:digit-lift} \emph{once} with base $B_s$ and $L = t$ digits yields $X_s := (D_s)^{[t]}_{B_s} \subset [0, B_s^t) \subseteq [0, N_0)$ in which every integer solution of $F_s = 0$ is constant, with density
\[
\frac{|X_s|}{N_0} = \left(\frac{|D_s|}{B_s}\right)^t \left(\frac{B_s}{B_M}\right)^t \ge 2^{-O_{m,a}(t^2)} \left(\frac{1}{M + 1}\right)^t = 2^{-O_{m,a}(t^2)}.
\]
Let $S_{\ge 3} := \{s \in [M] : k_s \ge 3\}$. Choosing independent uniform random shifts $\sigma_s \in [-N_0, N_0]$ for $s \in S_{\ge 3}$ (fixing one shift to $0$), the expected intersection size is
\[
\mathbb{E}\Bigl[\Bigl|\bigcap_{s \in S_{\ge 3}} (X_s + \sigma_s)\Bigr|\Bigr] \ge N_0 \prod_{s \in S_{\ge 3}} \frac{|X_s|}{2 N_0 + 1} \ge 2^{t^3 - O_{m,a}(t^2)},
\]
yielding a set $X \subset [0, N_0)$ of size $|X| \ge 2^{t^3 - O_{m,a}(t^2)}$ avoiding all nonconstant integer solutions of $F_s = 0$ for every $s \in S_{\ge 3}$ by translation invariance.

\medskip\noindent\textbf{Step 4 (Prime field and interpolation to all $n$).}
By Bertrand's postulate, pick a prime $p$ with $U_0 < p < 2 U_0$, where $U_0 := \max\bigl(P_0(m, a),\, 2 m C_Y P_B N_0\bigr)$. For every $k_s = 2$ circuit, $c^\top Y^{(s)}_{\cdot, 1} \equiv A_s \not\equiv 0 \pmod{B_s}$ (since $1 \le A_s \le D_{\max} < B_s$), so $c^\top Y^{(s)}_{\cdot, 1}$ is a nonzero integer of magnitude $< m C_Y P_B < p$, while all elements of $X \subset [0, N_0)$ are distinct modulo~$p$; thus~\eqref{eq:a11-circuit} holds for all $k_s = 2$ circuits. For every $k_s \ge 3$ circuit, every integer syndrome has magnitude $< m C_Y P_B N_0 < p$, so vanishing modulo~$p$ forces vanishing in $\Z$, contradicting distinctness of columns by Step~3. Thus $(H_{\mathrm{col}}^* \bmod p, \Lambda)$ is MR for $T_{m \times |X|}(a, 1, 1)$ over $\F_p$.

Finally, $\log_2 p = \log_2 N_0 + \log_2 P_B + O_{m,a}(1) = t^3 + O_{m,a}(t^2)$ while $\log_2 |X| \ge t^3 - O_{m,a}(t^2)$. Selecting the least $t \ge t_0(m, a)$ with $|X| \ge n$ and discarding excess columns (with finite small-$n$ values absorbed into $O_{m,a}(\cdot)$ and interpolation gap $(t + 1)^3 - t^3 = O(t^2)$) gives $\log_2 p \le \log_2 n + O_{m,a}((\log n)^{2/3})$ for all $n \ge 2$, proving Part~(2).
\end{proof}

\section{Unbounded Fixed-Characteristic Lower Bound via Prime-Power Group Algebras}
\label{sec:unbounded-sep}

For any prime $p$ and integer $K \ge 3$, let
\[
\Gamma_{p, K} := \min_{0 < x < 1} \frac{1 + x + \dots + x^{p-1}}{x^{(p-1)/K}} < p
\]
be the Lov\'asz--Sauermann constant~\cite{LS2019} (note $\Gamma_{2, K} = 2^{H_2(1/K)}$, where $H_2(u) := -u\log_2 u - (1-u)\log_2(1-u)$).

\begin{theorem}[Unbounded Fixed-Characteristic Lower Bound]
\label{thm:unbounded-sep}
Let $p$ be a fixed prime and $m \ge 3$ be an odd integer. Set $D := (m + 1)/2$, $K_m := D + 1 = (m + 3)/2$, $s := 1 + v_p(m!\,D!)$, and $t := \lfloor (p - 1)(d + s - 1)/(D + 1) \rfloor + 1$. Then every MR grid code for $T_{m\times n}(1, 1, 1)$ over $\F_{p^d}$ satisfies the explicit finite bound
\begin{equation}
\label{eq:finite-gp}
n \le m(m - 1)\, s\, M, \qquad M := \#\bigl\{\alpha \in \{0, \dots, p-1\}^d : |\alpha| < t\bigr\}.
\end{equation}
For general $m \ge 3$ (discarding one row when $m$ is even, so $K_m = \lfloor (m + 3)/2 \rfloor$), this implies
\[
q_p(m, n, 1, 1, 1) = \Omega_{p,m}\!\left(n^{1 / \log_p \Gamma_{p, K_m}}\right) = \Omega_{p,m}\!\left(n^{\Omega_p(m / \log m)}\right),
\]
with $1 / \log_p \Gamma_{p, K_m} = (1 + o(1)) \frac{m}{2(p-1)\log_p m} \to \infty$ as $m \to \infty$. In characteristic~$2$,
\[
q_2(m, n, 1, 1, 1) = \Omega_m\!\left((n\sqrt{\log n})^{1 / H_2(1 / K_m)}\right).
\]
\end{theorem}

\begin{proof}
Write $m = 2D - 1 \ge 3$ ($K_m = D + 1$). Identify the additive group of $\F_{p^d}$ with $G := \F_p^d$ with standard basis $e_1, \dots, e_d$. Let $\lambda_{a, j} \in G$ ($a \in [m], j \in [n]$) be an MR labeling, and for each ordered pair of distinct rows $e = (a, b)$ put $u_e(j) := \lambda_{a, j} - \lambda_{b, j} \in G$. By~\eqref{eq:h1-cycle}, for distinct rows $a_1, \dots, a_k$ and distinct columns $j_1, \dots, j_k$ ($2 \le k \le m$, $a_{k+1} = a_1$), $\sum_{\ell=1}^k u_{(a_\ell, a_{\ell+1})}(j_\ell) \neq 0$ in $G$.

\medskip\noindent\textbf{Step 1 (Prime-power group algebra and augmentation nilpotence).}
Set $R := \Z / p^s \Z$ with $s = 1 + v_p(m!\,D!)$, and form the commutative group algebra $R[G]$ with basis $\{[g] : g \in G\}$ and multiplication $[g][h] = [g + h]$. Let $I \subset R[G]$ be the augmentation ideal and set $X_r := [e_r] - 1 \in I$ ($1 \le r \le d$). Since every $g = (g_1, \dots, g_d) \in \{0, \dots, p-1\}^d$ satisfies
\[
[g] = \prod_{r=1}^{d} (1 + X_r)^{g_r},
\]
$R[G]$ is $R$-spanned by the reduced monomials $\{X^\alpha : \alpha \in \{0, \dots, p-1\}^d\}$, and $I$ is generated over $R[G]$ by $X_1, \dots, X_d$. Moreover, $(1 + X_r)^p = [p e_r] = [0] = 1$ gives
\[
X_r^p = -\sum_{j=1}^{p-1} \binom{p}{j} X_r^j \in p\, I.
\]
We prove by induction on $u \in \{1, \dots, s\}$ that for every integer $a \ge (p - 1)(d + u - 1) + 1$,
\[
I^a \subseteq p^u R[G].
\]
First, for any integer $b \ge (p - 1)d + 1$, we claim $I^b \subseteq p \cdot I^{b - (p - 1)}$ (note $b - (p - 1) \ge (p - 1)(d - 1) + 1 \ge 1$). Indeed, $I^b$ is generated as an $R[G]$-module by monomials $X^\beta$ of total degree $|\beta| = b$. By the pigeonhole principle, every such $\beta \in \Z_{\ge 0}^d$ has some coordinate $\beta_r \ge p$. Substituting $X_r^p = -\sum_{j=1}^{p-1} \binom{p}{j} X_r^j$ (where $p \mid \binom{p}{j}$ for all $1 \le j \le p - 1$ and the total degree drops by $p - j \le p - 1$) writes $X^\beta$ as a sum of terms in $p \cdot I^{b - (p - j)} \subseteq p \cdot I^{b - (p - 1)}$. Since $p \cdot I^{b - (p - 1)}$ is an ideal of $R[G]$, $R[G]$-linearity gives $I^b \subseteq p \cdot I^{b - (p - 1)}$.
\begin{itemize}\itemsep1pt
\item \emph{Base case ($u = 1$):} If $a \ge (p - 1)d + 1$, taking $b = a$ gives $I^a \subseteq p \cdot I^{a - (p - 1)} \subseteq p R[G]$.
\item \emph{Inductive step ($u \to u + 1$):} If $a \ge (p - 1)(d + u) + 1$, then $a \ge (p - 1)d + 1$ and $a - (p - 1) \ge (p - 1)(d + u - 1) + 1$, so the degree-drop inclusion and the induction hypothesis give
\[
I^a \subseteq p \cdot I^{a - (p - 1)} \subseteq p \cdot (p^u R[G]) = p^{u+1} R[G].
\]
\end{itemize}
Setting $u = s$ yields $I^{(p-1)(d + s - 1) + 1} \subseteq p^s R[G] = 0$ in $R[G]$.

With $t = \lfloor (p - 1)(d + s - 1)/(D + 1) \rfloor + 1$, we have $(D + 1) t \ge (p - 1)(d + s - 1) + 1$, so $I^{(D+1)t} = 0$. Furthermore, because $R[G]$ is already $R$-spanned by the reduced monomials $\{X^\alpha : \alpha \in \{0, \dots, p-1\}^d\}$ and every such monomial with $|\alpha| \ge t$ lies in $I^t$, the quotient $R[G] / I^t$ is generated as an $R$-module by the $M$ reduced monomials with $|\alpha| < t$, so $|R[G] / I^t| \le p^{sM}$.

\medskip\noindent\textbf{Step 2 (Disjoint interpolation sets).}
Order the $L := m(m - 1)$ ordered pairs of distinct rows as $e_1, \dots, e_L$ and set $U_0 := [n]$. For $\ell = 1, \dots, L$, greedily choose $P_{e_\ell} \subseteq U_{\ell-1}$ by adding an index $j \in U_{\ell-1}$ whose image $[u_{e_\ell}(j)] \bmod I^t$ lies outside the $R$-submodule of $R[G]/I^t$ generated by the previously selected elements. Since $R[G]/I^t$ is a finite abelian $p$-group of order at most $p^{sM}$, each addition increases the submodule order by at least a factor of $p$ by Lagrange's theorem, so $|P_{e_\ell}| \le sM$. Put $U_\ell := U_{\ell-1} \setminus P_{e_\ell}$.

Suppose toward a contradiction that $n > m(m - 1) s M$. Then $U_L \neq \emptyset$; fix a column $i \in U_L$. The sets $P_{e_1}, \dots, P_{e_L}, \{i\}$ are pairwise disjoint, and for every ordered pair $e$ there exist $c_{e, j} \in R$ such that
\[
[u_e(i)] \equiv \sum_{j \in P_e} c_{e, j} [u_e(j)] \pmod{I^t}.
\]
Multiplying by $[-u_e(i)] \in R[G]$ (preserving the ideal $I^t$) gives
\[
W_e := \sum_{j \in P_e} c_{e, j} [u_e(j) - u_e(i)] \equiv 1 \pmod{I^t}, \qquad B_e := W_e - 1 \in I^t.
\]
Hence every product of $D + 1$ elements $B_e$ lies in $I^{(D+1)t} = 0$.

\medskip\noindent\textbf{Step 3 (Path and cycle identities).}
Let $\tau : R[G] \to R$ extract the coefficient of $[0]$. For any nonempty simple directed row path $P = (a_0 \to a_1 \to \dots \to a_k)$ ($1 \le k \le m - 1$, distinct rows), expanding $\prod_{e \in P} W_e$ chooses one column $j_\ell \in P_{(a_{\ell-1}, a_\ell)}$ per edge; these $k$ columns are pairwise distinct and distinct from~$i$. The baseline terms telescope:
\[
\sum_{\ell=1}^{k} \bigl(u_{(a_{\ell-1}, a_\ell)}(j_\ell) - u_{(a_{\ell-1}, a_\ell)}(i)\bigr)
= \sum_{\ell=1}^{k} u_{(a_{\ell-1}, a_\ell)}(j_\ell) + u_{(a_k, a_0)}(i),
\]
which is the syndrome of a simple $(k + 1)$-column grid cycle on distinct rows $a_0, \dots, a_k$ and distinct columns $j_1, \dots, j_k, i$, hence nonzero in $G$ by MR. Thus $\tau(\prod_{e \in P} W_e) = 0$. Likewise, for any simple directed row cycle $C = (a_1 \to \dots \to a_k \to a_1)$ ($2 \le k \le m$, distinct rows; note $P_{(a,b)} \cap P_{(b,a)} = \emptyset$ at $k = 2$ since ordered pairs were processed separately), the baseline terms telescope to~$0$, leaving a simple $k$-column cycle, so $\tau(\prod_{e \in C} W_e) = 0$.

For any edge set $S$, put $b(S) := \tau(\prod_{e \in S} B_e) \in R$. Then $b(\emptyset) = 1$, $b(S) = 0$ whenever $|S| > D$, and every nonempty simple directed path or cycle $F$ satisfies
\begin{equation}
\label{eq:b-id}
\sum_{S \subseteq F} b(S) = \tau\!\Bigl(\prod_{e \in F} (1 + B_e)\Bigr) = \tau\!\Bigl(\prod_{e \in F} W_e\Bigr) = 0 \quad \text{in } R.
\end{equation}

\medskip\noindent\textbf{Step 4 (Symmetrization and linear-forest polynomials).}
For \emph{every} directed edge subset $S$, define $\bar{b}(S) := \sum_{\pi \in S_m} b(\pi S) \in R$. Then $\bar{b}(\emptyset) = m!$, $\bar{b}(S) = 0$ whenever $|S| > D$, and $\sum_{S \subseteq F} \bar{b}(S) = 0$ in $R$ for every nonempty simple directed path or cycle $F$ (by summing~\eqref{eq:b-id} over $\pi \in S_m$). Whenever $F$ is a simple directed path $P_k$ ($1 \le k \le m - 1$), every subset $S \subseteq F$ is a directed linear forest; whenever $F$ is a simple directed cycle $C_k$ with $k > D$, every subset $S \subseteq F$ with $|S| \le D$ is a proper subgraph of $F$ and hence a directed linear forest. On such subsets, $S_m$-invariance implies that $\bar{b}(S)$ depends only on the unordered multiset of component edge-lengths of $S$ (its \emph{shape} $\sigma$).

For a nonempty shape $\sigma$ consisting of $c_\sigma \ge 1$ components whose positive edge-lengths sum to $j_\sigma \ge 1$ with multiplicities $(m_r)$, let $a_\sigma := c_\sigma! / \prod_r m_r!$ be the number of distinct ordered $c_\sigma$-tuples $(\ell_1, \dots, \ell_{c_\sigma})$ having multiset $\sigma$. Every contributing shape has $j_\sigma \le D$ (since $b(S) = 0$ for $|S| > D$) and $j_\sigma + c_\sigma \le m = 2D - 1$ (vertex count), hence $1 \le c_\sigma \le D - 1$. Even when $\sigma$ contains repeated component lengths (such as $\sigma = \{1, 1\}$ with $a_{\{1,1\}} = 1$), the counts $N_\sigma(P_k)$ and $N_\sigma(C_k)$ of subgraphs $S$ of shape $\sigma$ obey exact bijections:
\begin{itemize}\itemsep1pt
\item \emph{Directed path $P_k$ ($k$ edges, $k + 1$ vertices):} An occurrence $S \subseteq P_k$ of shape $\sigma$ is uniquely specified by (i)~the left-to-right ordered tuple $(\ell_1, \dots, \ell_{c_\sigma})$ of maximal contiguous edge-run lengths ($a_\sigma$ choices) and (ii)~the $c_\sigma + 1$ counts $(g_0, g_1, \dots, g_{c_\sigma})$ of unused edges before, between, and after the runs, satisfying $g_0, g_{c_\sigma} \ge 0$, $g_1, \dots, g_{c_\sigma - 1} \ge 1$ (consecutive components are vertex-disjoint and must be separated by at least one unused edge), and $\sum_{r=0}^{c_\sigma} g_r = k - j_\sigma$. Substituting $g'_0 := g_0 + 1 \ge 1$ and $g'_{c_\sigma} := g_{c_\sigma} + 1 \ge 1$ bijects the gap tuples with compositions of $k - j_\sigma + 2$ into $c_\sigma + 1$ positive parts, yielding
\[
N_\sigma(P_k) = a_\sigma \binom{k - j_\sigma + 1}{c_\sigma}
\]
for every integer $k \ge j_\sigma - 1$ (evaluating to~$0$ automatically whenever $j_\sigma + c_\sigma > k + 1$).
\item \emph{Directed cycle $C_k$ ($k > j_\sigma$ edges):} Because $k > j_\sigma$, every $j_\sigma$-edge subset $S \subseteq C_k$ is a proper linear forest whose $c_\sigma$ components are pairwise vertex-disjoint and therefore distinct as edge subsets even when their lengths coincide. Consequently, there are exactly $c_\sigma N_\sigma(C_k)$ pairs $(S, C^*)$ consisting of an occurrence $S \subseteq C_k$ of shape $\sigma$ and a distinguished component $C^*$ of $S$. Reading clockwise around $C_k$ from the first edge of $C^*$ bijects $(S, C^*)$ with triples consisting of (i)~the starting edge of $C^*$ ($k$ choices), (ii)~any linear ordering $(\ell_1, \dots, \ell_{c_\sigma})$ of $\sigma$, whose first entry is $|C^*|$ and whose remaining entries give the clockwise component lengths following $C^*$ ($a_\sigma$ choices), and (iii)~the $c_\sigma$ positive gap lengths $g_1, \dots, g_{c_\sigma} \ge 1$ of unused edges following each component, summing to $k - j_\sigma$ ($\binom{k - j_\sigma - 1}{c_\sigma - 1}$ compositions). Conversely, every such triple uniquely reconstructs $(S, C^*)$ because all gaps are at least $1$ and $k > j_\sigma$. Dividing by $c_\sigma$ gives
\[
N_\sigma(C_k) = a_\sigma \frac{k}{c_\sigma} \binom{k - j_\sigma - 1}{c_\sigma - 1}
\]
whenever $k - j_\sigma - 1 \ge 0$.
\end{itemize}
Lift each $\bar{b}(\sigma) \in R$ to an integer representative $\tilde{b}_\sigma \in \Z$ and clear denominators by $D!$ (valid since $c_\sigma! \mid D!$ for $c_\sigma \le D - 1$):
\[
P(k) := D!\Bigl[m! + \sum_{\sigma} a_\sigma \tilde{b}_\sigma \binom{k - j_\sigma + 1}{c_\sigma}\Bigr],
\qquad
C(k) := D!\Bigl[m! + \sum_{\sigma} a_\sigma \tilde{b}_\sigma \frac{k}{c_\sigma}\binom{k - j_\sigma - 1}{c_\sigma - 1}\Bigr].
\]
Both $P(k)$ and $C(k)$ belong to $\Z[k]$ and have degree at most $D - 1$. For every $k \in \{D - 1, D, \dots, 2D - 2\}$ ($D$ consecutive integers), we have $k - j_\sigma + 1 \ge 0$ for all shapes $\sigma$ and $k \le m - 1$, so~\eqref{eq:b-id} gives $P(k) \equiv 0 \pmod{p^s}$. By the Newton forward-difference identity $P(k) = \sum_{r=0}^{D-1} (\Delta^r P)(D - 1) \binom{k - (D - 1)}{r}$ (each $(\Delta^r P)(D - 1)$ is an integer linear combination of those $D$ vanishing values, and $\binom{k - (D - 1)}{r} \in \Z$), we conclude $P(k) \equiv 0 \pmod{p^s}$ for \emph{all} $k \in \Z$.

\medskip\noindent\textbf{Step 5 (Degree drop and contradiction).}
Set $Q(k) := C(k) - P(k - 1) \in \Z[k]$. The constant terms $D!\,m!$ cancel, and for every shape $\sigma$,
\[
\frac{k}{c}\binom{k - j - 1}{c - 1} - \binom{k - j}{c}
= \frac{j}{c}\binom{k - j - 1}{c - 1},
\]
which has degree $c - 1 \le D - 2$. Thus $\deg Q \le D - 2$. For the $D - 1$ consecutive integers $k \in \{D + 1, \dots, 2D - 1\}$, we have $k - j_\sigma - 1 \ge 0$ and $k \le m$, so $C(k) \equiv 0 \pmod{p^s}$ by~\eqref{eq:b-id} while $P(k - 1) \equiv 0 \pmod{p^s}$ everywhere, giving $Q(k) \equiv 0 \pmod{p^s}$. Applying Newton forward differences again yields $Q(k) \equiv 0 \pmod{p^s}$ for every $k \in \Z$, and hence
\[
C(0) = Q(0) + P(-1) \equiv 0 \pmod{p^s}.
\]
Yet every shape term in $C(k)$ carries an explicit factor $k$, so $C(0) = D!\,m!$, contradicting $s = 1 + v_p(m!\,D!)$. This proves~\eqref{eq:finite-gp}.

\medskip\noindent\textbf{Step 6 (Asymptotic exponent).}
For any $x \in (0, 1)$,
\[
M \le x^{-(t-1)}(1 + x + \dots + x^{p-1})^d \le x^{-(p-1)(s-1)/(D+1)} \Bigl(\frac{1 + x + \dots + x^{p-1}}{x^{(p-1)/(D+1)}}\Bigr)^d.
\]
Minimizing over $x \in (0, 1)$ gives $M = O_{p,m}(\Gamma_{p, K_m}^d)$ (strictly achieved in $(0, 1)$ since $K_m \ge 3$). At $p = 2$, Stirling's formula refines this to $M = \sum_{j=0}^{t-1} \binom{d}{j} = O_m(2^{d H_2(1/K_m)} / \sqrt{d})$. Inverting~\eqref{eq:finite-gp} for $q = p^d$ gives both asymptotic lower bounds, and optimizing $x = \Theta_p(1/K)$ yields $\log_p \Gamma_{p, K} = \frac{p-1}{K}\log_p K + O_p(1/K)$, proving $1 / \log_p \Gamma_{p, K_m} = (1 + o(1)) \frac{m}{2(p-1)\log_p m} \to \infty$.
\end{proof}

\begin{remark}[Worked Verification for $m = 3$ and $m = 5$]
\label{rem:worked-m3-m5}
To illustrate Steps~4--5 concretely (including repeated-length shapes), we write out both polynomials explicitly for $m = 3$ and $m = 5$:
\begin{itemize}\itemsep1pt
\item \textbf{$m = 3$ ($D = 2$, $K_3 = 3$, $D!\,m! = 12$):} The only contributing shapes ($j \le 2$, $j + c \le 3$) are $\{1\}$ ($j=1, c=1, a=1$) and $\{2\}$ ($j=2, c=1, a=1$), giving $P(k) = 2[6 + \tilde{b}_{\{1\}} k + \tilde{b}_{\{2\}}(k - 1)]$ and $C(k) = 2[6 + \tilde{b}_{\{1\}} k + \tilde{b}_{\{2\}} k]$. Here $P(1) = 2(6 + \tilde{b}_{\{1\}})$ and $P(2) = 2(6 + 2\tilde{b}_{\{1\}} + \tilde{b}_{\{2\}})$ vanish modulo $p^s$ ($s = 1 + v_p(12)$), forcing $P(k) \equiv 0 \pmod{p^s}$ for all $k \in \Z$. Meanwhile $Q(k) = C(k) - P(k - 1) = 2(\tilde{b}_{\{1\}} + 2\tilde{b}_{\{2\}})$ has degree $0 = D - 2$ and vanishes at $k = 3$ (from $C(3) = 2(6 + 3\tilde{b}_{\{1\}} + 3\tilde{b}_{\{2\}}) \equiv 0$), so $C(0) = Q(0) + P(-1) = 12 \equiv 0 \pmod{p^s}$, contradiction. Equation~\eqref{eq:finite-gp} yields $n \le 6 s M$, recovering the $\TCSF$ constant $\Gamma_{p, 3}$~\cite{BCCGNU2017,LS2019}.
\item \textbf{$m = 5$ ($D = 3$, $K_5 = 4$, $D!\,m! = 720$):} The five contributing shapes ($j \le 3$, $j + c \le 5$) and their exact counts in $P_2, P_3, P_4$ and $C_4, C_5$ are:
\begin{center}
\footnotesize
\setlength{\tabcolsep}{4.5pt}
\begin{tabular}{@{}lccccccc@{}}
\toprule
Shape $\sigma$ & $(j_\sigma, c_\sigma, a_\sigma)$ & $N_\sigma(P_2)$ & $N_\sigma(P_3)$ & $N_\sigma(P_4)$ & $N_\sigma(C_4)$ & $N_\sigma(C_5)$ & Term in $Q(k) = C(k) - P(k-1)$ \\
\midrule
$\{1\}$ & $(1, 1, 1)$ & $2$ & $3$ & $4$ & $4$ & $5$ & $6\tilde{b}_{\{1\}}$ \\
$\{2\}$ & $(2, 1, 1)$ & $1$ & $2$ & $3$ & $4$ & $5$ & $12\tilde{b}_{\{2\}}$ \\
$\{1, 1\}$ & $(2, 2, 1)$ & $0$ & $1$ & $3$ & $2$ & $5$ & $6\tilde{b}_{\{1,1\}}(k - 3)$ \\
$\{3\}$ & $(3, 1, 1)$ & $0$ & $1$ & $2$ & $4$ & $5$ & $18\tilde{b}_{\{3\}}$ \\
$\{2, 1\}$ & $(3, 2, 2)$ & $0$ & $0$ & $2$ & $0$ & $5$ & $18\tilde{b}_{\{2,1\}}(k - 4)$ \\
\bottomrule
\end{tabular}
\end{center}
Note in particular the repeated-length shape $\sigma = \{1, 1\}$ ($a_{\{1,1\}} = 1$), which appears $1$ time in $P_3$ ($\{e_1, e_3\}$), $3$ times in $P_4$, $2$ times in $C_4$ ($\{e_1, e_3\}$ and $\{e_2, e_4\}$), and $5$ times in $C_5$. Because $P(k)$ has degree at most $2$ and vanishes modulo $p^s$ ($s = 1 + v_p(720)$) at $k = 2, 3, 4$, it vanishes modulo $p^s$ for all $k \in \Z$; $Q(k)$ has degree at most $1 = D - 2$ and vanishes at $k = 4, 5$, hence everywhere in $\Z$, forcing $C(0) = Q(0) + P(-1) = 720 \equiv 0 \pmod{p^s}$, contradiction.
\end{itemize}
\end{remark}

\begin{proposition}[Exact Puncturing Reduction for Arbitrary $T_{m\times n}(a, b, h)$]
\label{prop:puncturing}
For all integers $1 \le a < m$, $1 \le b < n$, and $h \ge 1$ under the standard tensor-product MDS local-check topology $T_{m\times n}(a, b, h)$ (noting that MDS local checks are also forced automatically by MR whenever $m \ge a + h + 1$ and $n \ge b + h + 1$), puncturing $a - 1$ rows and $b - 1$ columns yields
\[
q(m, n, a, b, h) \ge q(m - a + 1,\; n - b + 1,\; 1, 1, h), \qquad
q_p(m, n, a, b, h) \ge q_p(m - a + 1,\; n - b + 1,\; 1, 1, h)
\]
for every prime $p$. Consequently, every fixed-characteristic and characteristic-free lower bound in this paper transfers directly to $T_{m\times n}(a, b, h)$; in particular, for all fixed $a, b \ge 1$ and $m \ge a + 2$,
\[
q_p(m, n, a, b, 1) = \Omega_{p,m,a,b}\!\left(n^{1 / \log_p \Gamma_{p, K_{m - a + 1}}}\right) = \Omega_{p,m,a,b}\!\left(n^{\Omega_p((m - a) / \log m)}\right),
\]
combining with Theorem~\ref{thm:near-linear} to establish an unbounded characteristic gap for $T_{m\times n}(a, 1, 1)$ for every fixed $a \ge 1$ as $m - a \to \infty$.
\end{proposition}

\begin{proof}
Set $m' := m - a + 1$ and $n' := n - b + 1$, and partition the MDS local check matrices as $H_{\mathrm{col}} = [H_{\mathrm{col}, 1} \mid H_{\mathrm{col}, 2}]$ ($a \times m'$ and $a \times (a - 1)$) and $H_{\mathrm{row}} = [H_{\mathrm{row}, 1} \mid H_{\mathrm{row}, 2}]$ ($b \times n'$ and $b \times (b - 1)$). Since $H_{\mathrm{col}, 2}$ has full column rank $a - 1$, pick $w_{\mathrm{col}}^\top \in \F_q^{1\times a} \setminus \{0\}$ spanning its left kernel and $L_{\mathrm{col}} \in \F_q^{(a-1)\times a}$ with $L_{\mathrm{col}} H_{\mathrm{col}, 2} = I_{a-1}$. Put $\alpha^\top := w_{\mathrm{col}}^\top H_{\mathrm{col}, 1} \in (\F_q^\times)^{1\times m'}$ (every entry nonzero by MDS) and $Q := -L_{\mathrm{col}} H_{\mathrm{col}, 1} \in \F_q^{(a-1)\times m'}$. Because $\binom{w_{\mathrm{col}}^\top}{L_{\mathrm{col}}} H_{\mathrm{col}, 2} = \binom{0}{I_{a-1}}$, the stacked $a \times a$ matrix is invertible, so $H_{\mathrm{col}} \binom{y_1}{y_2} = 0 \iff \alpha^\top y_1 = 0$ and $y_2 = Q y_1$. Symmetrically $H_{\mathrm{row}} \binom{z_1}{z_2} = 0 \iff \beta^\top z_1 = 0$ and $z_2 = P z_1$ with $\beta \in (\F_q^\times)^{n'}$ and $P \in \F_q^{(b-1)\times n'}$. Hence
\[
\Phi(Y_{11}) := \begin{pmatrix} I_{m'} \\ Q \end{pmatrix} Y_{11} \begin{pmatrix} I_{n'} & P^\top \end{pmatrix}
\]
is a canonical linear isomorphism from the $(1, 1)$ local code on $[m'] \times [n']$ (weights $\alpha, \beta$) onto the $(a, b)$ local code on $[m] \times [n]$, restricting for every $E' \subseteq [m'] \times [n']$ to an exact isomorphism $\ker(H_{\mathrm{local}}^{(1,1)}|_{E'}) \xrightarrow{\sim} \ker(H_{\mathrm{local}}^{(a,b)}|_{E})$ where $E := E' \cup (([m]\times[n]) \setminus ([m']\times[n']))$. The induced global parities $\widetilde{\Lambda}^{(r)} := [I_{m'}\; Q^\top]\, \Lambda^{(r)} \binom{I_{n'}}{P}$ preserve syndromes identically ($\langle \Lambda^{(r)}, \Phi(Y_{11}) \rangle = \langle \widetilde{\Lambda}^{(r)}, Y_{11} \rangle$), so MR for $T_{m\times n}(a, b, h)$ over $\F_q$ implies MR for $T_{m'\times n'}(1, 1, h)$ over $\F_q$. (Automatic MDS: if $H_{\mathrm{col}}|_S$ had a nonzero nullvector $v$ on $|S| = a$ rows, then for any $|T| = b + h + 1$ columns the pattern $S \times T$ is generically locally recoverable yet $\{v w^\top : w \in \ker(H_{\mathrm{row}}|_T)\}$ has dimension $\ge h + 1 > h$, violating MR.)
\end{proof}

\begin{theorem}[Exact Sharpness of the Unsymmetrized Path/Cycle Linear Relaxation]
\label{thm:km-sharp}
For every integer $m \ge 3$, set $K_m := \lfloor (m + 3)/2 \rfloor$ and $r := m - K_m = \lfloor (m - 2)/2 \rfloor$. There exists an explicit $S_m$-invariant rational assignment $b : \mathcal{P}(E(\vec{K}_m)) \to \mathbb{Q}$ satisfying:
\begin{enumerate}\itemsep1pt
\item $b(\emptyset) = 1$ and $b(S) = 0$ for every edge subset $S$ with $|S| > K_m$;
\item $\sum_{S \subseteq F} b(S) = 0$ in $\mathbb{Q}$ for \emph{every labeled} (unsymmetrized) nonempty simple directed path $F = P_k$ ($1 \le k \le m - 1$) and every labeled simple directed cycle $F = C_k$ ($2 \le k \le m$) in $\vec{K}_m$; and
\item clearing denominators by $m!$ produces an integral assignment $\bar{b}(S) := m!\, b(S) \in \Z$ with $\bar{b}(\emptyset) = m!$, which satisfies every labeled equation over $\Z$ (and hence modulo $p^s$ for every prime $p$ and every $s \ge 1$).
\end{enumerate}
Consequently, for every $m \ge 3$, no linear combination of the unsymmetrized path and cycle identities~\eqref{eq:b-id} with uniform edge-size cutoff $K_m$ derives a contradiction over $\mathbb{Q}$ (nor over $\Z / p^s \Z$ for any prime $p$ not dividing the denominators of $b$, in particular any $p > m$); moreover, for any prime $p$ and $s \ge 1$, any $\Z / p^s \Z$-linear derivation of $u \cdot b(\emptyset) \equiv 0 \pmod{p^s}$ must satisfy $v_p(u) \ge s - v_p(m!)$ (ruling out unit-coefficient contradictions whenever $s > v_p(m!)$ as well as any contradiction in the $m!$-scaled symmetrized system of Theorem~\ref{thm:unbounded-sep}). Furthermore, dropping $S_m$-invariance yields explicit \emph{labeled} $\{-1, 0, +1\}$-valued $\Z$-witnesses with $b(\emptyset) = 1$ (zero denominators, ruling out contradictions over \emph{every} ring $R$ whatsoever) for $m \in \{3, 4, 5\}$, while for $m \in \{5, 6\}$ ($K_m = 4$) an explicit $S_m$-invariant assignment with denominator~$15$ (invertible modulo $2^s$ for every $s \ge 1$) satisfies all $2{,}763$ combined labeled equations ($404$ at $m = 5$ and $2{,}359$ at $m = 6$) with $b(\emptyset) = 1$ directly over $\Z / 2^s \Z$.
\end{theorem}

\begin{proof}
Because $b$ is $S_m$-invariant, the labeled equation $\sum_{S \subseteq F} b(S) = 0$ depends only on whether $F$ is a path $P_k$ ($1 \le k \le m - 1$) or a cycle $C_k$ ($2 \le k \le m$), and every proper subset $S \subsetneq F$ contributes through its total edge count $j = |S|$ and component count $c = c(S)$ ($1 \le c \le j \le K_m$, $j + c \le m$). Write $B(j, c) := \sum_{\sigma: (j_\sigma, c_\sigma) = (j, c)} a_\sigma b(\sigma)$ for the weighted sum over linear-forest shapes of edge count $j$ and component count $c$. We will assign nonzero values only to the canonical shapes $(1^c)$ ($a_\sigma = 1$), $(1^{c-1}, 2)$ ($a_\sigma = c$), and $(1^{c-2}, 3)$ ($a_\sigma = c - 1$ for $c \ge 2$), plus full cycles $C_k$ ($2 \le k \le K_m$).

\medskip\noindent\textbf{Step 1 (Pascal atoms kill all path equations identically).}
Initialize $B(1, 1) := -1$ and $B(2, 1) := +1$ (on shapes $(1)$ and $(2)$). Together with $b(\emptyset) = 1$, for every $k \ge 1$ this base atom gives $1 - \binom{k}{1} + \binom{k - 1}{1} = 0$ in $P_k$ (at $k = 1$, $(2)$ does not embed and $1 - 1 = 0$), and contributes $1 - k + k = 1$ to $C_k$ for all $k \ge 3$. For each $c \in \{2, \dots, r + 1\}$ and any scalar $b_c \in \mathbb{Q}$, define the \emph{Pascal atom} adding $+b_c$ to $B(c, c)$, $-b_c$ to $B(c + 1, c)$ (omitted if $2c + 1 > m$, which occurs only when $m = 2r + 2$ is even and $c = r + 1$), and $-b_c$ to $B(c + 1, c - 1)$. Every retained pair $(j, c')$ satisfies $j \le r + 2 \le K_m$ and $j + c' \le m$. For any path $P_k$ ($1 \le k \le m - 1$):
\begin{itemize}\itemsep0pt
\item If $k < c$, none of the three atom shapes embeds into $P_k$ (each has at least $c$ edges), so the atom contributes $0$ identically.
\item If $k \ge c$, every upper argument below is nonnegative (so the exact combinatorial counts coincide with the polynomial binomials, evaluating to $0$ whenever $j + c' > k + 1$). By Pascal's identity, the atom's net contribution to $P_k$ is
\[
b_c \left[\binom{k - c + 1}{c} - \binom{k - c}{c} - \binom{k - c}{c - 1}\right] = 0
\]
(when $m = 2r + 2$ and $c = r + 1$, every $k \in \{r + 1, \dots, 2r + 1\}$ has $0 \le k - (r + 1) \le r < r + 1$, so the omitted $(r + 2, r + 1)$ shape has both true combinatorial count~$0$ and $\binom{k - r - 1}{r + 1} = 0$).
\end{itemize}
Hence $\sum_{S \subseteq P_k} b(S) = 0$ holds identically for all $1 \le k \le m - 1$ and arbitrary $b_2, \dots, b_{r+1} \in \mathbb{Q}$.

\medskip\noindent\textbf{Step 2 (Cycle collapse and integral polynomial expansion).}
For every $k \in \{K_m + 1, \dots, m\}$ and every $c \in \{2, \dots, r + 1\}$ (noting $k \ge c + 2$ since $K_m \ge r + 1$, and when $m = 2r + 2$, $c = r + 1$ the omitted term $(r + 2, r + 1)$ has $j + c' = m + 1 > k$ and never appears in $C_k$), the $c$-th Pascal atom contributes to $C_k$ precisely
\[
b_c \left[\frac{k}{c}\binom{k - c - 1}{c - 1} - \frac{k}{c}\binom{k - c - 2}{c - 1} - \frac{k}{c - 1}\binom{k - c - 2}{c - 2}\right]
= -\frac{b_c}{c(c - 1)}\, k \binom{k - c - 2}{c - 2}.
\]
Consider the degree-$r$ polynomial $C^*(k) := \binom{m - k}{r} / \binom{m}{r}$, which satisfies $C^*(0) = 1$ and $C^*(k) = 0$ for all $k \in \{K_m + 1, \dots, m\}$. Multiply $R(k) := (C^*(k) - 1)/k$ by $m!$: since $m! / \binom{m}{r} = K_m!\, r!$,
\[
m!\, R(k) = K_m!\, \frac{\prod_{i=0}^{r-1} (m - i - k) - \prod_{i=0}^{r-1} (m - i)}{k} \in \Z[k]
\]
is an \emph{integer-coefficient} polynomial of degree at most $r - 1$ (empty sum $0$ when $r = 0$, i.e., $m = 3$). By Vandermonde's identity, the polynomials $\bigl\{\binom{k - c - 2}{c - 2} : c = 2, \dots, r + 1\bigr\}$ (of exact degrees $0, 1, \dots, r - 1$) are $\Z$-unitriangularly related to the standard Newton binomial basis $\bigl\{\binom{k - 4}{d} : 0 \le d \le r - 1\bigr\}$, so every integer-valued polynomial of degree $\le r - 1$ is a unique $\Z$-linear combination of them. Thus there exist unique integers $\alpha_2, \dots, \alpha_{r+1} \in \Z$ such that
\[
m!\, R(k) = \sum_{c=2}^{r+1} \alpha_c \binom{k - c - 2}{c - 2}.
\]
Setting $b_c := -c(c - 1)\alpha_c / m!$ gives $1 + \sum_{c=2}^{r+1} \bigl(-\frac{b_c}{c(c-1)}\bigr) k \binom{k - c - 2}{c - 2} = 1 + k R(k) = C^*(k)$, which vanishes at every $k \in \{K_m + 1, \dots, m\}$. For each $k \in \{2, \dots, K_m\}$, set $b(C_k) := -\sum_{S \subsetneq C_k} b(S)$ (where the sum over proper subsets already includes $b(\emptyset) = 1$), satisfying all cycle equations $2 \le k \le K_m$ as well.

\medskip\noindent\textbf{Step 3 (Integrality of $m!\, b(S)$, labeled $\{-1, 0, +1\}$ $\Z$-witnesses for $m \in \{3, 4, 5\}$, and $m \in \{5, 6\}$ odd-denominator refinement).}
On the canonical shapes $(1^c)$, $(1^{c-1}, 2)$, and $(1^{c-2}, 3)$, multiplying by $m!$ gives $m!\, b_c = -c(c-1)\alpha_c \in \Z$, $m!\, b_c / c = -(c-1)\alpha_c \in \Z$, and $m!\, b_c / (c - 1) = -c\,\alpha_c \in \Z$, respectively; and each $m!\, b(C_k)$ ($2 \le k \le K_m$) is an integer combination of $m!$ and these integral values.

For $m = 3$ ($K_3 = 3$), the base atom with $b(C_2) = 1$ and $b(C_3) = -1$ is already $\{-1, 0, +1\}$-valued over $\Z$. For $m \in \{4, 5\}$ ($K_m = m - 1$; note that at $m = 4$ every $S_4$-invariant solution requires $b(\{1, 1\}) = 1/2$, so breaking $S_m$-symmetry is necessary for $b(\emptyset) = 1$ over $\Z$), start from the base atom ($b(\emptyset) = 1$, $b(P_1) = -1$, $b(P_2) = +1$, contributing $+1$ to every directed Hamiltonian cycle $C_m$). For each directed Hamiltonian cycle $C = (e_1, \dots, e_m)$ rooted at vertex~$0$, delete the two non-adjacent edges $e_1, e_3$ to obtain the $2$-component spanning linear forest $T(C) := C \setminus \{e_1, e_3\}$ ($|T(C)| = m - 2$), and add $+1$ to $b(T(C))$ and $-1$ to $b(T(C) \cup \{e_1\})$ and $b(T(C) \cup \{e_3\})$ (each of size $m - 1 = K_m$). Because $T(C)$ spans all $m$ vertices in two directed components, its unique Hamiltonian cycle completion is $C$ (so $T(C)$ contributes $0$ to every $C' \neq C$ and $+1 - 1 - 1 = -1$ to $C$), every simple path containing $T(C)$ must bridge its two components via \emph{exactly one} of $e_1, e_3$ (net contribution $+1 - 1 = 0$), and the supports across distinct $C$ are pairwise disjoint; finally setting $b(C_2) := +1$ and $b(C_k) := -1$ for $3 \le k \le m - 1$ (since $T(C)$ spans all $m$ vertices and never embeds in any shorter cycle, while the base atom contributes $1 - k + k = +1$ to every $C_k$ with $k \ge 3$) satisfies every labeled equation ($80/80$ at $m = 4$ and $404/404$ at $m = 5$) with $b(\emptyset) = 1$ and every value in $\{-1, 0, +1\}$.

Finally, for $m \in \{5, 6\}$ ($K_m = 4$), assigning $\beta(\emptyset) = 15$, assigning the same value to every linear-forest shape having a given $(j, c)$ via $(j, c) \mapsto -15, 15, 15, -15, -12, -3, 9, 4$ for $(1,1)$, $(2,1)$, $(2,2)$, $(3,1)$, $(3,2)$, $(3,3)$, $(4,1)$, $(4,2)$ (in particular, both $\{3, 1\}$ and $\{2, 2\}$ receive $4$), full cycles $C_j \mapsto 15(-1)^j$ ($2 \le j \le 4$), and $0$ for $|S| \ge 5$ yields exact zero sums on all $P_1, \dots, P_5$ and $C_2, \dots, C_6$ (hence all $2{,}763$ combined labeled equations: $404$ at $m = 5$ and $2{,}359$ at $m = 6$). Because $15$ is odd, it is invertible in $\Z / 2^s \Z$ for every $s \ge 1$, giving $b = \beta / 15$ with $b(\emptyset) = 1$ in $\Z / 2^s \Z$.
\end{proof}

Theorem~\ref{thm:km-sharp} shows that improving the fixed-characteristic exponent beyond $K_m = \lfloor (m + 3)/2 \rfloor$ cannot be accomplished by dropping $S_m$-symmetrization or reweighting~\eqref{eq:b-id} over $\mathbb{Q}$ (nor over $\Z / 2^s \Z$ at $m \in \{5, 6\}$, nor within the $m!$-scaled relaxation of Theorem~\ref{thm:unbounded-sep}); one must introduce nonlinear/multiplicative relations or move to tensor methods, as we do next for $m = 4$.

\section{Sharper Four-Row Bound via Support-Sensitive Slice Rank}
\label{sec:four-row}

Theorem~\ref{thm:unbounded-sep} gives $K_4 = 3$ at $m = 4$ (exponent $1.08897\dots$ in characteristic~$2$), matching $m = 3$. We now sharpen $K_4$ from $3$ to $4$.

\begin{theorem}[Four-Row Fixed-Characteristic Lower Bound]
\label{thm:four-row}
Every MR grid code for $T_{4\times n}(1, 1, 1)$ over $\F_{2^d}$ satisfies
\[
n \le 32 \sum_{j=0}^{\lfloor d/4 \rfloor} \binom{d}{j},
\]
and consequently
\[
q_2(4, n, 1, 1, 1) = \Omega\!\left((n\sqrt{\log n})^{1/H_2(1/4)}\right) = \Omega\bigl(n^{1.2326229\dots}\bigr).
\]
More generally, over every fixed prime $p$, $q_p(4, n, 1, 1, 1) = \Omega_p(n^{1/\log_p \Gamma_{p, 4}})$ with $1/\log_p \Gamma_{p, 4} > 1$.
\end{theorem}

As noted in Section~\ref{sec:intro}, the four-row cycle tensor $T(i, j, k, l) := \mathbf{1}[u_i + v_j + w_k - z_l = 0]$ need not be diagonal: the explicit characteristic-$2$ code with rows $0, (x,0), (0,x), (x,x)$ over $\F_2^r \oplus \F_2^r$ ($q < 4n^2$~\cite{Kurz2026Char2}) has $T(i, j, k, l) = \delta_{i, k} \delta_{j, l}$, which has partition rank~$1$ (ruling out direct partition-rank distinctness bounds~\cite{Naslund2020}) and $n^2$ opposite-index repetitions $(i, j, i, j)$. The following lemma shows that avoiding all-distinct and adjacent-equal nonconstant entries still forces linear slice rank.

\begin{lemma}[Coupled-Support Slice-Rank Lemma]
\label{lem:coupled-srank}
Let $\F$ be any field, and let $T : [n]^4 \to \F$ satisfy:
\begin{enumerate}\itemsep1pt
\item $T(i, i, i, i) \neq 0$ for every $i \in [n]$;
\item every nonconstant nonzero entry $(i_1, i_2, i_3, i_4)$ satisfies $i_1 = i_3$ or $i_2 = i_4$, and has no adjacent equalities ($i_1 \neq i_2$, $i_2 \neq i_3$, $i_3 \neq i_4$, $i_4 \neq i_1$); and
\item fixing any three coordinates leaves at most one value of the fourth coordinate with $T \neq 0$.
\end{enumerate}
Then $\srank(T) \ge n / 8$.
\end{lemma}

\begin{proof}
Suppose $T$ is a sum of $r_h$ slices in coordinate $h \in \{1, 2, 3, 4\}$, with $r := r_1 + r_2 + r_3 + r_4$. Write the one-variable factors of the slices in coordinate $h$ as vectors $f_h(j) \in \F^{r_h}$ ($j \in [n]$). Whenever $e_1, e_2, e_3, e_4 \in \F^n$ satisfy $\sum_{j=1}^n e_h(j) f_h(j) = 0$ for every $h$, each $e_h$ annihilates every slice in coordinate $h$, so the multilinear contraction vanishes:
\begin{equation}
\label{eq:srank-zero}
T(e_1, e_2, e_3, e_4) := \sum_{i_1, i_2, i_3, i_4} e_1(i_1) e_2(i_2) e_3(i_3) e_4(i_4)\, T(i_1, i_2, i_3, i_4) = 0.
\end{equation}

First observe a general sampling bound: for vectors $v_1, \dots, v_n \in \F^a$, let $S \subseteq [n]$ include each index independently with probability $\rho \in (0, 1)$, and let $E_i$ be the event $v_i \notin \operatorname{span}\{v_j : j \in S \setminus \{i\}\}$. Then $I(S) := \{i \in S : v_i \notin \operatorname{span}\{v_j : j \in S \setminus \{i\}\}\}$ is linearly independent, so $|I(S)| \le a$ always; since $\{i \in S\}$ is independent of $E_i$, $a \ge \mathbb{E}[|I(S)|] = \rho \sum_{i=1}^n \Pr(E_i)$, giving $\sum_{i=1}^n \Pr(E_i) \le a / \rho$.

Fix a central index $i \in [n]$ and put $U := [n] \setminus \{i\}$. By Property~(3), the pairs $(j, k) \in U^2$ with $T(j, i, k, i) \neq 0$ form a partial matching on $U$; extend it to a bijection $\pi_{13} : U \to U$. Similarly extend $\{(j, k) \in U^2 : T(i, j, i, k) \neq 0\}$ to a bijection $\pi_{24} : U \to U$. Draw independent unbiased bits $(s_j, a_j, b_j) \in \{0, 1\}^3$ for each $j \in U$, and define
\begin{align*}
P_1 &:= \{j \in U : s_j = 0,\, a_j = 0,\, b_j = 0\}, &
P_3 &:= \{j \in U : s_j = 0,\, a_j = 1,\, b_{\pi_{13}^{-1}(j)} = 1\}, \\
P_2 &:= \{j \in U : s_j = 1,\, a_j = 0,\, b_j = 0\}, &
P_4 &:= \{j \in U : s_j = 1,\, a_j = 1,\, b_{\pi_{24}^{-1}(j)} = 1\}.
\end{align*}
Then: (i)~$P_1, P_2, P_3, P_4$ are pairwise disjoint by $(s_j, a_j)$; (ii)~each marginal $P_h$ is an exact i.i.d.\ $\mathrm{Bernoulli}(1/8)$ subset of $U$ (for $P_3$ and $P_4$, distinct indices read distinct $s$-, $a$-, and $b$-bits because $\pi_{13}, \pi_{24}$ are bijections); and (iii)~no matched pair runs from $P_1$ to $P_3$ (as $j \in P_1 \implies b_j = 0$, whereas $\pi_{13}(j) \in P_3 \implies b_j = 1$) or from $P_2$ to $P_4$.

On the box $B_i := (\{i\} \cup P_1) \times (\{i\} \cup P_2) \times (\{i\} \cup P_3) \times (\{i\} \cup P_4)$, the unique nonzero entry of $T$ is $(i, i, i, i)$. Indeed, any nonconstant nonzero entry $(x_1, x_2, x_3, x_4) \in B_i$ has no adjacent equalities and satisfies $x_1 = x_3$ or $x_2 = x_4$. Because $P_1 \cap P_3 = \emptyset$ and $P_2 \cap P_4 = \emptyset$, $x_1 = x_3$ forces $x_1 = x_3 = i$; avoiding adjacent equalities forces $x_2 \in P_2$ and $x_4 \in P_4$, so $T(i, x_2, i, x_4) \neq 0$ implies $x_4 = \pi_{24}(x_2)$, contradicting~(iii). The case $x_2 = x_4$ is identical via $\pi_{13}$.

Let $E_{i, h}$ be the event $f_h(i) \notin \operatorname{span}\{f_h(j) : j \in P_h\}$. Although the joint coupling depends on~$i$, each marginal $P_h$ matches $S \setminus \{i\}$ for an i.i.d.\ $\mathrm{Bernoulli}(1/8)$ sample $S \subseteq [n]$. Applying the sampling bound with $\rho = 1/8$ per coordinate $h$ yields
\[
\sum_{i=1}^{n} \Pr\Bigl(\bigcup_{h=1}^{4} E_{i, h}\Bigr)
\le \sum_{h=1}^{4} \sum_{i=1}^{n} \Pr(E_{i, h})
\le \sum_{h=1}^{4} 8 r_h = 8 r.
\]
If $n > 8r$, then some $i \in [n]$ and some outcome of $(P_1, \dots, P_4)$ satisfy $f_h(i) \in \operatorname{span}\{f_h(j) : j \in P_h\}$ for all $h \in \{1, 2, 3, 4\}$. Writing $f_h(i) = \sum_{j \in P_h} \lambda_{h, j} f_h(j)$ and setting $e_h := \delta_i - \sum_{j \in P_h} \lambda_{h, j} \delta_j \in \F^n$, each $e_h$ is supported on $\{i\} \cup P_h$ with $e_h(i) = 1$ and satisfies $\sum_j e_h(j) f_h(j) = 0$. Contracting $T$ with $e_1 \otimes e_2 \otimes e_3 \otimes e_4$ picks up only the unique nonzero entry $(i, i, i, i)$ in $B_i$, giving
\[
T(e_1, e_2, e_3, e_4) = T(i, i, i, i) \neq 0,
\]
contradicting~\eqref{eq:srank-zero}. Therefore $\srank(T) = r \ge n / 8$.
\end{proof}

\begin{proof}[Proof of Theorem~\ref{thm:four-row}]
Gauge-normalize row~$3$ to $0$, writing rows $0, 1, 2$ as $a_j, b_j, c_j \in \F_{p^d}$. Put $u_j := a_j - b_j$, $v_j := b_j - c_j$, $w_j := c_j$, and $z_j := a_j$, so $u_j + v_j + w_j - z_j = 0$, and define $T(i, j, k, l) := \mathbf{1}[u_i + v_j + w_k - z_l = 0]$ over $\F_p$. We verify Properties~(1)--(3) of Lemma~\ref{lem:coupled-srank}:
\begin{enumerate}\itemsep1pt
\item Every diagonal entry satisfies $T(i, i, i, i) = 1 \neq 0$, establishing Property~(1).
\item Consider any nonconstant tuple $(i, j, k, l)$ with $T(i, j, k, l) \neq 0$. It cannot be all-distinct, as that would violate an $8$-cycle on $(0, 1, 2, 3)$. Nor can it have an adjacent equality:
\begin{itemize}\itemsep0pt
\item $i = j$: $(a_i - c_i) + c_k - a_l = 0$; distinct $(i, k, l)$ violates a $6$-cycle on $\{0, 2, 3\}$, and pairwise coincidences violate $4$-cycles on $\{0, 2\}$, $\{0, 3\}$, or $\{2, 3\}$, forcing $i = j = k = l$.
\item $j = k$: $(a_i - b_i) + b_j - a_l = 0$; distinct $(i, j, l)$ violates a $6$-cycle on $\{0, 1, 3\}$, and coincidences violate $4$-cycles on $\{0, 1\}$, $\{0, 3\}$, or $\{1, 3\}$, forcing constancy.
\item $k = l$: $(a_i - b_i) + (b_j - c_j) + (c_k - a_k) = 0$; distinct $(i, j, k)$ violates a $6$-cycle on $\{0, 1, 2\}$, and coincidences violate $4$-cycles on $\{0, 1\}$, $\{1, 2\}$, or $\{0, 2\}$, forcing constancy.
\item $l = i$: $-b_i + (b_j - c_j) + c_k = 0$; distinct $(i, j, k)$ violates a $6$-cycle on $\{1, 2, 3\}$, and coincidences violate $4$-cycles on $\{1, 2\}$, $\{1, 3\}$, or $\{2, 3\}$, forcing constancy.
\end{itemize}
Because a nonconstant nonzero tuple $(i, j, k, l)$ is not all-distinct yet has no adjacent equalities, it must satisfy $i = k$ or $j = l$, establishing Property~(2).
\item Each of $u, v, w, z$ is injective by $4$-cycles on rows $\{0,1\}$, $\{1,2\}$, $\{2,3\}$, $\{0,3\}$, so fixing any three coordinates leaves at most one value of the fourth with $T \neq 0$, establishing Property~(3).
\end{enumerate}
Hence Lemma~\ref{lem:coupled-srank} yields $\srank(T) \ge n / 8$. Representing $T$ over $\F_p^d$ as
\[
T(i, j, k, l) = \prod_{\nu=1}^{d} \bigl(1 - (u_{i,\nu} + v_{j,\nu} + w_{k,\nu} - z_{l,\nu})^{p-1}\bigr),
\]
every monomial has total degree at most $d(p - 1)$ with individual variable degrees at most $p - 1$, so at least one of the four coordinate blocks has degree at most $\lfloor d(p - 1)/4 \rfloor$. Grouping by that block yields $\srank(T) \le 4 \Gamma_{p, 4}^d$ in general, and $\srank(T) \le 4 \sum_{j=0}^{\lfloor d/4 \rfloor} \binom{d}{j}$ at $p = 2$. Combining with $\srank(T) \ge n/8$ yields $n \le 32 \sum_{j=0}^{\lfloor d/4 \rfloor} \binom{d}{j}$ at $p = 2$ (hence $q_2 = \Omega((n\sqrt{\log n})^{1/H_2(1/4)})$ by Stirling's formula, $1/H_2(1/4) \approx 1.2326229$) and $n \le 32 \Gamma_{p, 4}^d$ for every fixed prime~$p$.
\end{proof}

\begin{proposition}[Five-Row Partition Classification, Universal Linear-Mask Slice Rank, and Method Barriers]
\label{prop:t5-t6-dichotomy}
Let $T_m(x_0, \dots, x_{m-1}) := \mathbf{1}\bigl[\sum_{\ell=0}^{m-1}(\Lambda_{\ell, x_\ell} - \Lambda_{\ell+1, x_\ell}) = 0\bigr]$ denote the $m$-row cycle indicator tensor of a $T_{m\times n}(1, 1, 1)$ MR grid code over $\F_q$ ($\ell + 1$ mod $m$). Then:
\begin{enumerate}\itemsep1pt
\item \textbf{Exact $52$-partition classification of $T_5$ (all characteristics):} Across all $B_5 = 52$ set partitions of $\{0, 1, 2, 3, 4\}$, $T_5 = 1$ on the $1$ constant partition (`aaaaa`), $T_5 = 0$ on precisely the $26$ nonconstant partitions in which every block is a contiguous cyclic arc of $C_5$ ($10$ four-, $10$ six-, $5$ eight-, and $1$ ten-cycle), and $T_5$ may be nonzero only on the $25$ partitions containing a non-contiguous block ($5$ cyclic orbits of $5$: `ababb`, `ababc`, `aacbc`, Type-A `acbcc`, and Type-B `abdcd`), while satisfying the partial-Latin property (fixing any $4$ coordinates leaves at most $1$ value of the $5$th).
\item \textbf{Universal linear-subspace rigidity and $5$-vs.-$6$ dichotomy:} For \emph{every} prime $p$ and every subspace $K \le \F_p^5$ containing $\mathbf{1}$ whose tensor $\mathbf{1}[x \in K^r]$ avoids all $26$ forbidden partitions, $\dim_{\F_p}(K) \le 2$. In particular, for \emph{every} binary linear-mask $5$-row MR grid code ($n = 2^r$, $\Lambda_{a, x} = M_a x$ with distinct masks $M_a \in \F_2^k$) and \emph{every one} of its $12$ cyclic row orderings, $\srank(T_5) = n$ (specifically $T_5 = \delta_{x_0, x_2}\delta_{x_1, x_3}\delta_{x_3, x_4}$ for $U_5 = (0, 1, 2, 3, 4)$). By contrast, the $6$-row binary linear-mask MR code $U_6 = (0, 1, 2, 3, 4, 5) \subset \F_2^3$ ($q \le N^3$~\cite{Kurz2026Char2}) collapses sublinearly:
\[
\srank(T_6) \le 3 \sum_{j=0}^{\lfloor r/3 \rfloor} \binom{r}{j} = O\!\left(\frac{n^{H_2(1/3)}}{\sqrt{\log n}}\right) = o(n).
\]
\item \textbf{Sharpness of both support hypotheses:}
\begin{itemize}\itemsep0pt
\item Dropping a single forbidden $4$-cycle partition (`[[0,4],[1,2,3]]`): over $\F_2^r$, the tensor $S_5(x_0, \dots, x_4) := \delta_{x_1, x_3}\,\mathbf{1}[x_0 + x_2 + x_4 = x_1]$ satisfies diagonal support, partial-Latin, and $25/26$ forbidden partitions, yet $\srank_{\F_2}(S_5) \le 3 \sum_{j \le r/3} \binom{r}{j} = o(n)$.
\item Dropping partial-Latin while keeping \emph{all $26$} forbidden partitions: for every $n \ge 2$, the $0$-$1$ tensor $T_{\mathrm{bomb}}(x_0, \dots, x_4) := \delta_{x_1, x_3}\delta_{x_1, x_4}\allowbreak(\delta_{x_0, x_1} + \delta_{x_2, x_1} - 1)$ over $\F_2$ satisfies $T_{\mathrm{bomb}}(i, \dots, i) = 1$ and vanishes on all $26$ forbidden partitions (violating partial-Latin for $n \ge 3$), yet $\srank(T_{\mathrm{bomb}}) = 2$.
\item Occurrence of Type-B triples in MR codes: combining any $\TCSF$ set $(a_x, b_x, c_x = a_x + b_x)$ in $\F_2^r$ with a Sidon set $\gamma_x \in \F_2^{2r}$ via rows $(a_x, 0)$, $(b_x, 0)$, $(c_x, \gamma_x)$, $(b_x, \gamma_x)$, $(0, 0)$ yields a valid $T_{5\times n}(1, 1, 1)$ MR code over $\F_2^{3r}$ whose cycle tensor $T_5(x_0, \dots, x_4) = \delta_{x_1, x_3}\mathbf{1}[c_{x_0} + c_{x_1} + a_{x_2} + a_{x_4} = 0]$ can contain Type-B (`abdcd`) triples (unlike binary linear-mask codes; concretely, $a = (0, 1, 2, 4)$, $b = (0, 7, 8, 9)$, $c = (0, 6, 10, 13)$ in $\F_2^4$ with distinct unit-vector Sidon labels $\gamma_x \in \F_2^4$ gives a valid $T_{5\times 4}(1, 1, 1)$ MR code with Type-B entry $(0, 1, 2, 1, 3)$), showing why Lemma~\ref{lem:coupled-srank}'s matching-only elimination does not directly extend to $m = 5$.
\end{itemize}
\end{enumerate}
\end{proposition}

\begin{proof}
(1) In the signed circulation $\sum_{\ell=0}^4 (\Lambda_{\ell, x_\ell} - \Lambda_{\ell+1, x_\ell})$, each row appears once with $+1$ and once with $-1$. Merging equal variables along a set partition $\Pi$ of $\{0, 1, 2, 3, 4\}$ cancels adjacent equal indices and leaves a simple $2b$-cycle ($\beta_1 = 1$, forbidden by MR) precisely when $\Pi$ has $b \in \{2, 3, 4, 5\}$ blocks each forming a contiguous cyclic arc of $C_5$: choosing $b$ cut-edges of $C_5$ gives $\binom{5}{2} + \binom{5}{3} + \binom{5}{4} + \binom{5}{5} = 10 + 10 + 5 + 1 = 26$ forbidden partitions, leaving $1$ diagonal and $52 - 27 = 25$ non-contiguous partitions ($5$ cyclic orbits of $5$). Fixing $4$ coordinates leaves at most one $5$th value by $4$-cycles.

(2) Let $K \le \F_p^5$ contain $\mathbf{1}$ and avoid all $26$ forbidden partitions, and suppose $\dim_{\F_p}(K) \ge 3$; choose a $3$-dimensional subspace $W \le K$ with $\mathbf{1} \in W$ ($\dim(W / \operatorname{span}(\mathbf{1})) = 2$). No nonzero $w \in W / \operatorname{span}(\mathbf{1})$ can satisfy $w_i = w_{i+1} = w_{i+2}$ (every nonconstant coarsening of `[[i,i+1,i+2],[i+3],[i+4]]` is a forbidden $4$- or $6$-cycle). Hence $w \mapsto (w_1 - w_2, w_2 - w_3)$ is a bijection $W / \operatorname{span}(\mathbf{1}) \xrightarrow{\sim} \F_p^2$, yielding basis representatives $u = (u_0, 0, 0, 1, u_4)$ and $v = (v_0, 1, 0, 0, v_4)$ modulo $\operatorname{span}(\mathbf{1})$. Avoiding forbidden partitions on $u$ forces $u_0 \neq 0$ and ($u_4 = 0$ or $u_0 = 1$); symmetrically on $v$, $v_4 \neq 0$ and ($v_0 = 0$ or $v_4 = 1$). We eliminate all four cases:
\begin{itemize}\itemsep0pt
\item $u_4 = 0, v_0 = 0$: $u + u_0 v = (u_0, u_0, 0, 1, u_0 v_4)$ has contiguous $\{0, 1\}$ with $0 \neq u_0, u_0 v_4 \neq 0$, forcing $u_0 = 1$; symmetrically $v + v_4 u$ forces $v_4 = 1$; then $u + v = (1, 1, 0, 1, 1)$ is the forbidden $4$-cycle `[[0,1,3,4],[2]]`.
\item $u_4 = 0, v_4 = 1$ ($v_0 \neq 0$): if $v_0 = 1$, $v = (1, 1, 0, 0, 1)$ is the forbidden $4$-cycle `[[4,0,1],[2,3]]`; otherwise $w := (1 - v_0)u + u_0 v = (u_0, u_0, 0, 1 - v_0, u_0)$ has contiguous $3$-arc $\{4, 0, 1\}$, forbidden.
\item $u_0 = 1, v_0 = 0$ ($u_4 \neq 0$): identical to the previous case by cyclic reflection $(0, 1, 2, 3, 4) \mapsto (4, 3, 2, 1, 0)$.
\item $u_0 = 1, v_4 = 1$ ($u_4, v_0 \neq 0$): if $u_4 = 1$ or $v_0 = 1$, $u$ or $v$ is a forbidden $4$-cycle. Otherwise $(1 - v_0)u + v = (1, 1, 0, 1 - v_0, (1 - v_0)u_4 + 1)$ avoids forbidden partitions only if $(v_0 - 1)u_4 = 1$, and symmetrically $u + (1 - u_4)v$ forces $(u_4 - 1)v_0 = 1$; subtracting yields $u_4 = v_0 =: t$ with $t^2 - t - 1 = 0$ (hence $p \ge 5$ and $t \notin \{0, 1, 2\}$). Then $u - v = (1 - t, -1, 0, 1, t - 1)$ has five pairwise distinct entries (`abcde`), a forbidden $10$-cycle.
\end{itemize}
Thus $\dim_{\F_p}(K) \le 2$ for every prime $p$. For any binary linear-mask $5$-row MR code in any cyclic row ordering, the cycle-vanishing subspace $K \le \F_2^5$ contains $\mathbf{1}$, avoids all $26$ forbidden partitions, and therefore satisfies $\dim_{\F_2}(K) \le 2$. A binary subspace of dimension at most~$2$ containing $\mathbf{1}$ is either $\operatorname{span}(\mathbf{1})$ (yielding the diagonal tensor $T_5 = \delta_{x_0, x_1}\cdots\delta_{x_3, x_4}$) or $\operatorname{span}(\mathbf{1}, v)$ for a nonconstant $v \in \F_2^5$ whose two constant blocks form an allowed `ababb` partition of sizes $\{2, 3\}$ (no singleton block can occur by the partial-Latin property); in every case, $T_5$ factors as a product of Kronecker-delta blocks on the equality classes (specifically $T_5 = \delta_{x_0, x_2}\delta_{x_1, x_3}\delta_{x_3, x_4}$ for $U_5 = (0, 1, 2, 3, 4)$), whose exact slice rank is $\srank(T_5) = n$ by nondegenerate contraction (as in~\cite{SawinTao2016}; also cross-checked computationally across all $35$ normalized codes in $\F_2^3$ and $364$ in $\F_2^4$ across all $12$ cyclic orders in \texttt{verify\_001a\_v2\_breakthroughs.py}). By contrast, for $U_6 = (0, 1, 2, 3, 4, 5)$ the consecutive cyclic differences $(1, 3, 1, 7, 1, 5)$ yield $T_6 = \delta_{x_1, x_3}\delta_{x_3, x_5}\mathbf{1}[x_0 + x_2 + x_4 = x_1]$, whose degree-$r$ polynomial expansion over the three odd coordinates gives $\srank(T_6) \le 3\sum_{j \le r/3} \binom{r}{j} = o(n)$ (topologically, $\alpha(C_6) = 3$ embeds an unconstrained $3$-sum on the three odd coordinates, whereas $\alpha(C_5) = 2$ leaves a size-$1$ gap whose bridging is the forbidden $6$-cycle `[[0],[1,2,3],[4]]`).

(3) On $S_5 = \delta_{x_1, x_3}\mathbf{1}[x_0 + x_2 + x_4 = x_1]$, expanding $\mathbf{1}[x_0 + x_2 + x_4 = x_1]$ across $(x_0, x_2, x_4)$ gives $\srank_{\F_2}(S_5) = o(n)$ while violating only the $4$-cycle partition `[[0,4],[1,2,3]]` at $(a, b, b, b, a)$. On $T_{\mathrm{bomb}} = \delta_{x_1, x_3}\delta_{x_1, x_4}(\delta_{x_0, x_1} + \delta_{x_2, x_1} - 1)$ over $\F_2$, rewriting $T_{\mathrm{bomb}} = \mathbf{1}_{x_2}\cdot \delta_{x_1,x_3}\delta_{x_1,x_4}\delta_{x_0,x_1} + \mathbf{1}_{x_0}\cdot \delta_{x_1,x_3}\delta_{x_1,x_4}(\delta_{x_2,x_1} - 1)$ shows $\srank(T_{\mathrm{bomb}}) \le 2$; conversely, for every $n \ge 2$, restricting $T_{\mathrm{bomb}}$ to two symbols $\{0, 1\}^5$ yields $\delta_{x_0, x_2}\delta_{x_1, x_3}\delta_{x_1, x_4}$, every single-coordinate flattening of which has rank~$2$, forcing $\srank(T_{\mathrm{bomb}}) \ge 2$. Moreover, $T_{\mathrm{bomb}}$ is supported solely on the allowed patterns `aaaaa`, `ababb`, and `acbcc` (avoiding all $26$ forbidden partitions, while violating partial-Latin for every $n \ge 3$ at $(1, 0, x_2, 0, 0)$ for all $x_2 \in [n] \setminus \{0\}$). Finally, for the $\TCSF$+Sidon code with rows $(a_x, 0), (b_x, 0), (c_x, \gamma_x), (b_x, \gamma_x), (0, 0)$ over $\F_2^{3r}$, every $4$-, $6$-, $8$-, and $10$-cycle either reduces to a $\TCSF$ equation on the $\F_2^r$ half or triggers the Sidon property on $\gamma_x$ (no distinct $2$- or $4$-sum collisions), while its cyclic-order tensor $T_5(x_0, x_1, x_2, x_3, x_4) = \delta_{x_1, x_3}\mathbf{1}[c_{x_0} + c_{x_1} + a_{x_2} + a_{x_4} = 0]$ admits non-diagonal Type-B (`abdcd`) solutions whenever $c_{x_0} + c_{x_1} = a_{x_2} + a_{x_4}$ with distinct $(x_0, x_1, x_2, x_4)$ (for instance $a = (0, 1, 2, 4)$, $b = (0, 7, 8, 9)$, $c = (0, 6, 10, 13)$ in $\F_2^4$ with standard-basis Sidon vectors $\gamma_x \in \F_2^4$, where $c_0 + c_1 = 6 = a_2 + a_3$ yields the Type-B entry $(0, 1, 2, 1, 3)$, verified across every simple cycle in \texttt{verify\_001a\_v2\_breakthroughs.py}).
\end{proof}

Because $z = u + v + w$ couples the four coordinate sets in Theorem~\ref{thm:four-row}, tightness results for independent $4$-colored sum-free sets~\cite{LS2019} do not transfer here, and the true characteristic-$2$ exponent of $q_2(4, n, 1, 1, 1)$ remains open in $[1.23262\dots, 2]$.

\section{Unconditional Characteristic-Free Lower Bounds and Barriers for \texorpdfstring{$h \ge 2$}{h >= 2}}
\label{sec:hge2}

\begin{figure}[htbp]
\centering
\includegraphics[width=\linewidth]{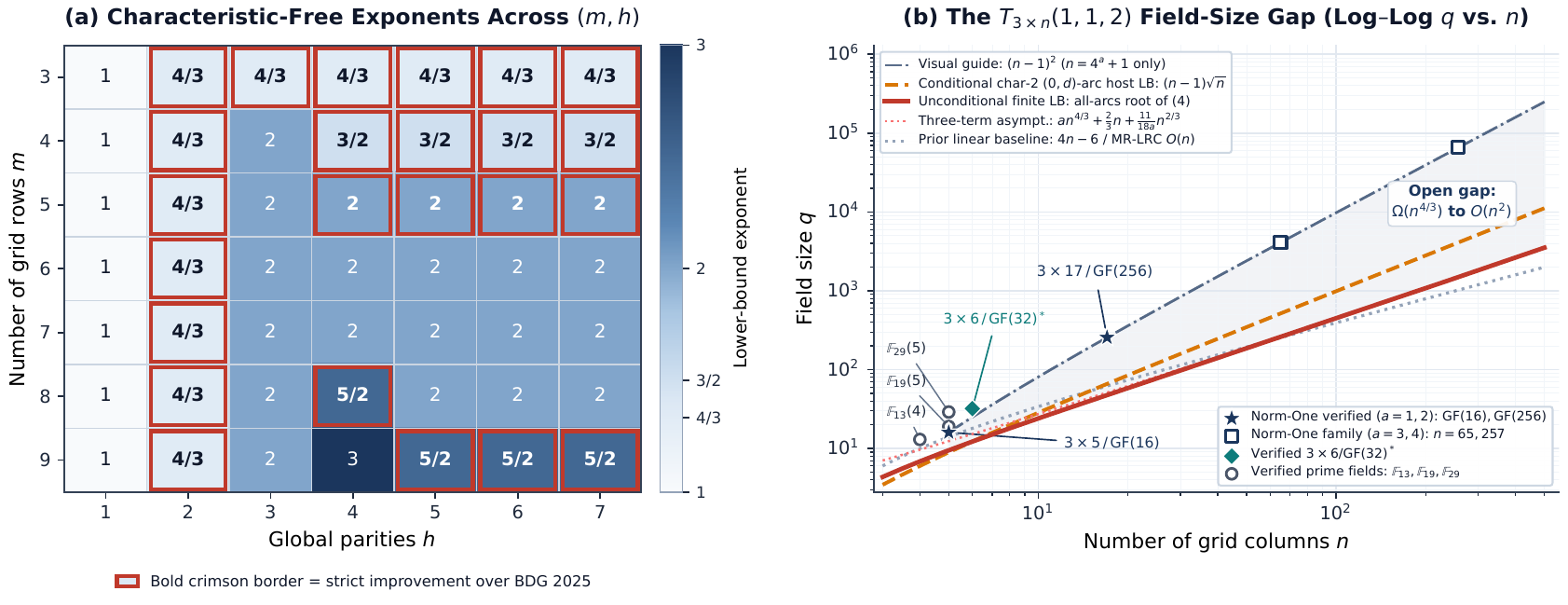}
\caption{Characteristic-free lower bounds for $h \ge 2$. (a)~Best known unconditional lower-bound exponent across $(m, h)$, combining Theorems~\ref{thm:h2-3n}, \ref{thm:hge2-general}, and~\ref{thm:hypertree}, the row-saving reduction of Lemma~\ref{lem:row-saving}, and the unconditional $n^{h-1}$ lower bound of~\cite{BDG2025} (Theorem~22); bold crimson borders mark cells strictly improving upon~\cite{BDG2025} (including $(8, 4)$ and $(9, 5..7)$ upgraded to $5/2$ by Theorem~\ref{thm:hypertree}). (b)~Log--log field-size landscape for $T_{3\times n}(1, 1, 2)$, comparing the exact all-arcs finite lower bound~\eqref{eq:h2-all-arcs} (Theorem~\ref{thm:h2-3n}, with three-term asymptotics $2^{-1/3} n^{4/3} + \frac{2}{3} n + \frac{11}{18\cdot 2^{-1/3}} n^{2/3}$) and the conditional Denniston $(0, d)$-arc host bound $(n - 1)\sqrt{n}$ (Remark~\ref{rem:max-arc}) against the prior linear baseline ($4n - 6$ / MR-LRC $O(n)$), discrete norm-one constructions at admissible widths $n = 4^a + 1$ ($q = (n - 1)^2$~\cite{Kurz2026Char2}, with a thin visual guide), and verified finite characteristic-$2$ and prime-field witnesses.}
\label{fig:mh-landscape}
\end{figure}

We now establish unconditional lower bounds for $T_{m\times n}(1, 1, h)$ at $h \ge 2$ that hold over \emph{every} finite field $\F_q$ regardless of characteristic, together with an all-arcs $h = 2$ sharpening across all $m \ge 3$, a structural analysis of multi-cycle Betti budgets and point-flat Expander Mixing Lemma cardinality ceilings at $m = 3$, and a row-saving reduction. Figure~\ref{fig:mh-landscape} summarizes the resulting characteristic-free lower-bound exponent map across $(m, h)$ alongside the $T_{3\times n}(1, 1, 2)$ field-size gap.

\begin{theorem}[All-Arcs Unconditional Lower Bound for $T_{m\times n}(1, 1, 2)$]
\label{thm:h2-3n}
Over any finite field $\F_q$ (of arbitrary characteristic) and all integers $m, n \ge 3$, set $M := \binom{n}{2}$, $a := 2^{-1/3}$, and
\[
\kappa_m := \frac{\binom{m}{2}}{\lfloor m / 2 \rfloor} = \begin{cases} m - 1, & m \text{ even}, \\ m, & m \text{ odd}. \end{cases}
\]
Every MR grid code for $T_{m\times n}(1, 1, 2)$ satisfies
\begin{equation}
\label{eq:h2-all-arcs}
(q - 2)^2 M \le (q^2 - n^2)\left[\left(1 - \frac{\kappa_m}{q + 1}\right) M + q - 2n + 2\right],
\end{equation}
which at $m = 3$ ($\kappa_3 = 3$) specializes to $(q + 1)(q - 2)^2 M \le (q^2 - n^2)\bigl((q - 2)M + (q + 1)(q - 2n + 2)\bigr)$. Consequently, for every fixed $m \ge 3$,
\begin{equation}
\label{eq:h2-asymp}
q(m, n, 1, 1, 2) \ge a\, n^{4/3} + \frac{2}{3} n + \frac{2 + 3\kappa_m}{18 a}\, n^{2/3} - O_m(n^{1/3}) = \Omega(n^{4/3})
\end{equation}
(at $m = 3$, $\frac{11}{18 a} \approx 0.76995$).
\end{theorem}

\begin{proof}
First fix any three rows, say $\{0, 1, 2\}$, gauge-normalize row~$2$ to $(0, 0) \in \F_q^2$, and set $A_i := \Lambda_{0, i}$, $B_i := \Lambda_{1, i}$, and $C_i := A_i - B_i \in \F_q^2$ ($1 \le i \le n$), so $A_i = B_i + C_i$. For every $2$-core $E \subseteq K_{3,n}$ with $\beta_1(E) \le 2$, the global parity map is injective on $\ker_{\F_q}(H_{\mathrm{grid}}|_E)$.

\medskip\noindent\textbf{Step 1 (Arc property and direction disjointness).}
Since $n \ge 3$, for any three distinct columns $i, j, k$, $K_{2, 3}$ on rows $\{0, 2\}$ has $\beta_1 = 2$, forcing $A_i - A_j$ and $A_i - A_k$ to be linearly independent. Thus $A := \{A_1, \dots, A_n\}$ is an $n$-arc in $\AG(2, q)$ (no three collinear), and the set $\mathcal{L}_A := \{\mathrm{line}(A_i, A_j) : 1 \le i < j \le n\}$ of $A$-secants has exact size $M = \binom{n}{2}$, each containing exactly $q - 2$ points outside $A$. By row symmetry, $B$ and $C$ are also $n$-arcs. Moreover, the chord-direction sets $D_A, D_B, D_C \subseteq \PG(1, q)$ are pairwise disjoint: if two chords from distinct row pairs (sharing a row) were parallel, the corresponding two $4$-cycles would have linearly dependent syndromes while being linearly independent in $\ker_{\F_q}(H_{\mathrm{grid}})$ with union cycle rank $\beta_1 = 2$, contradicting MR.

\medskip\noindent\textbf{Step 2 (Distinctness of all $n^2$ sums $B_k + C_l$).}
All $n^2$ sums $B_k + C_l$ ($1 \le k, l \le n$) are pairwise distinct in $\AG(2, q)$, with diagonal $\{B_i + C_i\} = A$ and off-diagonal set $P := \{B_k + C_l : k \neq l\}$ of exact size $n(n - 1) = 2M$ disjoint from $A$. Indeed, suppose $B_k + C_l = B_{k'} + C_{l'}$ with $(k, l) \neq (k', l')$. If $k = k'$ (so $l \neq l'$), $C_l - C_{l'} = 0$ is a vanishing $4$-cycle on $\{0, 1\}$; if $l = l'$ (so $k \neq k'$), $B_k - B_{k'} = 0$ is a vanishing $4$-cycle on $\{1, 2\}$. If $k \neq k'$ and $l \neq l'$, then $(B_k - B_{k'}) + (C_l - C_{l'}) = 0$ is the syndrome of the sum of the $4$-cycle on $\{1, 2\} \times \{k, k'\}$ and the $4$-cycle on $\{0, 1\} \times \{l, l'\}$. This sum is a nonzero local codeword (nonzero on row~$2$, which belongs only to the first cycle), and its union support has $(8, 7)$, $(7, 6)$, or $(6, 5)$ edges and vertices (depending on $|\{k, k'\} \cap \{l, l'\}| \in \{0, 1, 2\}$), so $\beta_1 = 2 \le h$ in every case, contradicting MR.

\medskip\noindent\textbf{Step 3 (Zero incidences $I(P, \mathcal{L}_A) = 0$).}
Suppose $z = B_k + C_l \in \mathrm{line}(A_i, A_j)$ ($k \neq l$, $i \neq j$), so $A_i - z$ and $A_i - A_j$ are linearly dependent. Swapping $i, j$ if $k = j$ or $l = j$, three cases remain:
\begin{itemize}\itemsep0pt
\item $\{k, l\} \cap \{i, j\} = \emptyset$: $A_i - (B_k + C_l) = (B_i - B_k) + (C_i - C_l)$ is the syndrome of the $6$-cycle $(0,i)\text{--}(2,i)\text{--}(2,k)\text{--}(1,k)\text{--}(1,l)\text{--}(0,l)\text{--}(0,i)$ (the $(1,i)$ term cancels in every characteristic), linearly independent from the $4$-cycle $A_i - A_j$ on $\{0, 2\} \times \{i, j\}$ (column~$k$ vs.\ column~$j$), with union having $8$ edges, $7$ vertices, $1$ component ($\beta_1 = 2$), contradicting MR.
\item $k = i$ ($l \neq i$): $A_i - z = C_i - C_l$ ($4$-cycle on $\{0, 1\} \times \{i, l\}$), independent from $A_i - A_j$ (row~$1$ vs.\ row~$2$), with union $\beta_1 = 2$ (both for $l = j$ and $l \neq j$).
\item $l = i$ ($k \neq i$): $A_i - z = B_i - B_k$ ($4$-cycle on $\{1, 2\} \times \{i, k\}$), identically giving $\beta_1 = 2$.
\end{itemize}
Hence $I(P, \mathcal{L}_A) = 0$.

\medskip\noindent\textbf{Step 4 (Single-arc Cauchy--Schwarz and all-arcs direction matching).}
For any row pair $X = \{r_1, r_2\} \subset [m]$ (picking any third row $r_3 \notin X$ to form the associated off-diagonal sumset $P_X$ of size $2M$ disjoint from the $n$-arc $X$ and every $X$-secant), let $r_X(v)$ count the chords of $X$ in direction $v \in \PG(1, q)$ ($\sum_v r_X(v) = M$), and set $R_X := \sum_{v \in \PG(1, q)} r_X(v)(r_X(v) - 1)$ (ordered pairs of parallel $X$-secants). Let $U_X := \bigcup_{L \in \mathcal{L}_X} L$, so $|U_X \setminus X| \le q^2 - 2M - n = q^2 - n^2$. Letting $\mu_X(x) := |\{L \in \mathcal{L}_X : x \in L\}|$ for $x \in U_X \setminus X$,
\[
S_1 := \sum_{x \in U_X \setminus X} \mu_X(x) = (q - 2) M,
\]
and counting ordered pairs of distinct $X$-secants meeting at $x \in U_X \setminus X$ (subtracting the $2(n - 2)M$ ordered pairs meeting on $X$ and the $R_X$ parallel pairs) gives
\[
S_2(X) := \sum_{x \in U_X \setminus X} \mu_X(x)^2 = M^2 + (q - 2n + 1) M - R_X.
\]
By Cauchy--Schwarz,
\begin{equation}
\label{eq:single-arc-cs}
(q - 2)^2 M^2 \le (q^2 - n^2)\bigl(M^2 + (q - 2n + 1) M - R_X\bigr).
\end{equation}
Now consider all $L := \binom{m}{2}$ row-pair arcs $X$ simultaneously. For any fixed direction $v \in \PG(1, q)$, the row pairs $X$ with $r_X(v) > 0$ must be pairwise vertex-disjoint (two row pairs sharing a row cannot share a chord direction by Step~1), so they form a matching of size at most $k := \lfloor m / 2 \rfloor$. Letting $\mathcal{A}_v := \{X : r_X(v) > 0\}$ ($|\mathcal{A}_v| \le k$), Cauchy--Schwarz across the at most $k(q + 1)$ active pairs $(X, v)$ yields
\[
\sum_{X} R_X = \sum_{v \in \PG(1, q)} \sum_{X \in \mathcal{A}_v} r_X(v)^2 - L M \ge \frac{(L M)^2}{k(q + 1)} - L M = L\left(\frac{\kappa_m M}{q + 1} - 1\right) M.
\]
Averaging~\eqref{eq:single-arc-cs} over all $L$ arcs, substituting this lower bound on $\frac{1}{L}\sum_X R_X$, and dividing by $M > 0$ proves~\eqref{eq:h2-all-arcs}.

\medskip\noindent\textbf{Step 5 (Three-term asymptotic expansion).}
Write~\eqref{eq:h2-all-arcs} as $G_{\kappa_m}(q) \ge 0$, where
\[
G_\kappa(q) := (q^2 - n^2)\left[\left(1 - \frac{\kappa}{q + 1}\right) M + q - 2n + 2\right] - (q - 2)^2 M.
\]
By Step~2, the $n^2$ distinct sums in $\AG(2, q)$ already force $q \ge n$. Dropping the negative term $-\kappa M / (q + 1)$ and $R_X \ge 0$ in~\eqref{eq:single-arc-cs} yields the polynomial inequality $F(q) := q^2(q - 2n + 1) + (2q + 3n - 6)M - n(q - 2n + 1) - 2M^2 \ge 0$ with $F'(q) = (q - n)(3q - n + 2) > 0$ on $(n, \infty)$ ($F'(n) = 0$), forcing $q = \Omega(n^{4/3})$ (and hence $G'_{\kappa_m}(q) = (3 + o(1)) q^2 > 0$ for all sufficiently large $n$). Substituting $q = a n^{4/3} + b n + c n^{2/3}$ with $M = \frac{1}{2}n(n - 1)$ into $G_{\kappa_m}(q)$, the coefficients of $n^4$, $n^{11/3}$, and $n^{10/3}$ are
\[
a^3 - \frac{1}{2}, \qquad a^2(3b - 2), \qquad a\left(3ac + 3b^2 - 4b + 1 - \frac{\kappa_m}{2}\right),
\]
whose successive vanishing fixes $a = 2^{-1/3}$, $b = \frac{2}{3}$, and $c = \frac{2 + 3\kappa_m}{18 a}$, leaving a remainder $O_m(n^3)$. Since $G'_{\kappa_m}(q) = (3a^2 + o(1)) n^{8/3}$ in this range, the root shift is $O_m(n^{1/3})$, proving~\eqref{eq:h2-asymp}.
\end{proof}

\begin{remark}[Elementary Projection Form of Theorem~\ref{thm:h2-3n}]
For each direction $v \in \PG(1, q)$, let $r_v(x) := \#\{(k, l) : \pi_v(B_k + C_l) = x\}$ and $E_v := \sum_x r_v(x)^2$. Counting differences of the $n^2$ distinct sums gives $\sum_v E_v = n^4 + q n^2$, while $E_v \ge n^4 / q$ everywhere. On each $A$-chord direction $v \in D_A$ carrying $m_v$ chords ($\sum m_v = \binom{n}{2}$), Step~3 forces $r_v = 2$ on those $m_v$ values, so Cauchy--Schwarz on the remaining $q - m_v$ values yields $E_v - n^4/q \ge m_v(n^2 - 2q)^2 / (q(q - m_v))$. Summing over $v \in D_A$ gives the inequality $(n - 1)(n^2 - 2q)^2 \le 2 q n (q^2 - n^2)$, recovering $q \ge (2^{-1/3} - o(1)) n^{4/3}$ in every characteristic.
\end{remark}

\begin{theorem}[General Characteristic-Free Lower Bound for $h \ge 2$]
\label{thm:hge2-general}
For all integers $m \ge 3$ and $h \ge 2$, set $r := \min(m, h + 1) \ge 3$. Then for all $n \ge r(h + 1)$,
\[
q(m, n, 1, 1, h) = \Omega_{m,h}\!\left(n^{2 - 2/r}\right).
\]
(Formally evaluating $2 - 2/\min(m, h + 1)$ at $h = 1$ gives $1$, matching the $n^{1+o(1)}$ regime of Theorem~\ref{thm:near-linear}.)
\end{theorem}

\begin{proof}
Working directly in the given $T_{m\times n}(1, 1, h)$ code over $\F_q$, gauge-normalize row $r - 1$ to $0 \in \F_q^h$. Discarding the $n - rb$ leftover columns, choose $r$ disjoint column blocks $C_0, \dots, C_{r-1} \subset [n]$ of size $b := \lfloor n / r \rfloor \ge h + 1$. Set $A_i := \Lambda_{0, i} \in \F_q^h$ for $i \in C_0$, and for each $j = (j_1, \dots, j_{r-1}) \in C_1 \times \dots \times C_{r-1}$ set
\[
p(j) := \sum_{\nu=1}^{r-1} \bigl(\Lambda_{\nu-1, j_\nu} - \Lambda_{\nu, j_\nu}\bigr) \in \F_q^h,
\]
so $A_i - p(j)$ is the global syndrome of the alternating $2r$-cycle $Z_{i, j}$ through rows $(0, r-1, r-2, \dots, 1, 0)$ and columns $(i, j_{r-1}, \dots, j_1)$.

\emph{Case 1: $h = r - 1$ ($r = h + 1 \le m$).} Set $s := 0$ and work in $\AG(r - 1, q) \subset \PG(r - 1, q)$. By $K_{2, h+1}$ on rows $\{0, r - 1\}$ ($\beta_1 = h$), the points $\{A_i : i \in C_0\}$ are in affine general position, so $\mathcal{H} := \{\aff(A_{i_1}, \dots, A_{i_{r-1}})\}$ has size $\binom{b}{r - 1} = \binom{b - s}{r - 1}$. Distinct tuples $j \neq j'$ differing in $k \in \{1, \dots, r - 1\}$ coordinates give $p(j) - p(j')$ as a sum of $k$ column-disjoint $4$-cycles ($\beta_1 = k \le h$), so $\mathcal{P} := \{p(j)\}$ has size $b^{r-1}$. An incidence $p(j) \in \aff(A_{i_1}, \dots, A_{i_{r-1}})$ creates a linear dependence among the syndromes of $Z_{i_1, j}$ and the $h - 1$ four-cycles on $\{0, r - 1\} \times \{i_1, i_u\}$ ($2 \le u \le r - 1$). These $h$ cycles are linearly independent in $\ker_{\F_q}(H_{\mathrm{grid}})$ because each four-cycle uniquely contains its private column $i_u$ while $Z_{i_1, j}$ uniquely contains $j_1, \dots, j_{r-1}$; their connected union has $2r + 2h - 2$ edges and $2r + h - 1$ vertices ($\beta_1 = h$), contradicting MR. Hence $I(\mathcal{P}, \mathcal{H}) = 0$.

\emph{Case 2: $h \ge r = m$.} Set $s := h - m + 1 \ge 1$, fix $c_0, \dots, c_{s-1} \in C_0$, let $W := \operatorname{span}\{A_{c_1} - A_{c_0}, \dots, A_{c_{s-1}} - A_{c_0}\}$ ($\dim W = s - 1 = h - m$), and let $\pi : \F_q^h \to \F_q^h / W \cong \F_q^m$ be the quotient map. Projecting from the affine $(s - 1)$-flat $A_{c_0} + W$ sends each $x \in \F_q^h \setminus (A_{c_0} + W)$ to the projective point $\overline{x} := [\pi(x - A_{c_0})] \in \PG(\F_q^h / W) \cong \PG(m - 1, q)$. Every $p(j)$ avoids $A_{c_0} + W$ (otherwise $A_{c_0} - p(j) \in W$ gives a dependence among $Z_{c_0, j}$ and the $s - 1$ four-cycles for $W$, whose union has $\beta_1 = s \le h$). All $b^{m-1}$ projected points $\overline{p(j)}$ are distinct: if $\overline{p(j)} = \overline{p(j')}$ for $j \neq j'$ differing in $k \in \{1, \dots, m - 1\}$ coordinates, then $\pi(p(j) - A_{c_0})$ and $\pi(p(j') - A_{c_0})$ are proportional, so $\alpha(A_{c_0} - p(j)) + \beta(A_{c_0} - p(j')) \in W$ for some $(\alpha, \beta) \neq (0, 0)$. This gives a nontrivial syndrome dependence among $Z_{c_0, j}$, $Z_{c_0, j'}$, and the $s - 1$ four-cycles on $\{0, m - 1\} \times \{c_0, c_u\}$ ($1 \le u \le s - 1$), which are linearly independent by their private columns ($c_u$ for the four-cycles and the $k \ge 1$ differing columns of $j, j'$); their union has $\beta_1 = (k + 1) + (s - 1) = k + s \le (m - 1) + (h - m + 1) = h$, contradicting MR. Likewise, for $C'_0 := C_0 \setminus \{c_0, \dots, c_{s-1}\}$ ($|C'_0| = b - s \ge m$), the $\binom{b - s}{m - 1}$ projected hyperplanes $\overline{\aff(A_{c_0}, \dots, A_{c_{s-1}}, A_{i_1}, \dots, A_{i_{m-1}})}$ are pairwise distinct and have zero incidences with $\overline{\mathcal{P}}$ (an incidence places $\pi(p(j) - A_{c_0})$ in $\operatorname{span}\{\pi(A_{i_1} - A_{c_0}), \dots, \pi(A_{i_{m-1}} - A_{c_0})\}$, yielding a dependence among $Z_{c_0, j}$ and $h - 1$ private-column four-cycles, with union $\beta_1 = h$).

In both cases, we have $\mathcal{P}, \mathcal{H}$ in $\PG(d, q)$ ($d := r - 1$) with $I(\mathcal{P}, \mathcal{H}) = 0$, $|\mathcal{P}| = b^{r-1} = \Omega_r(n^{r-1})$, and $|\mathcal{H}| = \binom{b - s}{r - 1} = \Omega_{m,h}(n^{r-1})$. Since the point-hyperplane incidence graph of $\PG(d, q)$ has $N_d = (q^{d+1}-1)/(q-1)$ vertices per side, degree $N_{d-1}$, and second singular value $\lambda_2 = q^{(d-1)/2}$, the expander mixing lemma gives $(N_{d-1}/N_d) |\mathcal{P}| |\mathcal{H}| \le q^{(d-1)/2} \sqrt{|\mathcal{P}| |\mathcal{H}|}$, hence $|\mathcal{P}| |\mathcal{H}| \le q^{d+1}(1 + O(1/q)) = q^r(1 + O(1/q))$. Therefore $n^{2r - 2} = O_{m,h}(q^r)$, i.e., $q = \Omega_{m,h}(n^{2 - 2/r})$.
\end{proof}

Why does Theorem~\ref{thm:hge2-general} stall at $n^{4/3}$ for $m = 3$ and every $h \ge 2$? The following proposition identifies two structural obstructions in this framework: combining multiple private-column anchored $2r$-cycles immediately exceeds the MR cycle-rank budget $\beta_1 \le h$, and within the natural point-vs.-$d_F$-flat Expander Mixing Lemma cardinality model on $3$ rows, the resulting exponent is provably capped at $4/3$ for all $h \ge 2$.

\begin{proposition}[Multi-Cycle Betti Obstruction and Conditional Point-Flat EML Ceiling]
\label{prop:eml-barrier}
\leavevmode
\begin{enumerate}\itemsep1pt
\item \textbf{Multi-cycle Betti obstruction:} For any $r \ge 3$, $t \ge 1$, and $s \ge 0$, consider the union of $t$ alternating $2r$-cycles traversing the same $r$ rows, sharing one anchor column on their common endpoint row pair and otherwise using disjoint private columns, together with $s$ private-column $4$-cycles anchored on the \emph{same} anchor column and endpoint row pair. This union has exact cycle rank
\[
\beta_1 = (t - 1)(r - 1) + s + 1.
\]
In particular, whenever $1 \le t \le h$, setting $s = h - t$ yields $\beta_1 = h + (t - 1)(r - 2)$, which strictly exceeds the MR recoverability threshold~$h$ whenever $t \ge 2$.
\item \textbf{Conditional point-flat EML ceiling at $m = 3$:} In $\PG(h, q)$ ($h \ge 2$), consider any zero-incidence pair $(\mathcal{P}, \mathcal{F})$ of points and $d_F$-flats ($1 \le d_F \le h - 1$) satisfying the cardinality model $|\mathcal{F}| = \Theta_h(n^{d_F + 1})$ (flats spanned by $d_F + 1$ points of $A$, consuming cycle-rank budget $d_F$) and $|\mathcal{P}| = O_h(n^{\min(h,\, 2(h - d_F))})$ (the budget-limited range of $3$-row column-difference sums). The point-$d_F$-flat Expander Mixing Lemma bound $|\mathcal{P}||\mathcal{F}| \le O_h(q^{(h - d_F)(d_F + 2)})$ yields exponent
\[
\gamma(h, d_F) := \frac{\min\bigl(h,\, 2(h - d_F)\bigr) + d_F + 1}{(h - d_F)(d_F + 2)} \le \frac{h + 2}{h + 1} \le \frac{4}{3}
\]
for every $h \ge 2$ and every $1 \le d_F \le h - 1$, with equality $\gamma(2, 1) = 4/3$ uniquely at $(h, d_F) = (2, 1)$.
\end{enumerate}
\end{proposition}

\begin{proof}
(1) The union subgraph is connected with $|E| = 2 + 2t(r - 1) + 2s$ edges and $|V| = r + 1 + t(r - 1) + s$ vertices (all $t$ anchored $2r$-cycles and all $s$ anchored $4$-cycles share the two anchor-column edges on the common endpoint row pair), giving $\beta_1 = |E| - |V| + 1 = (t - 1)(r - 1) + s + 1$; substituting $s = h - t$ ($1 \le t \le h$) gives $h + (t - 1)(r - 2) > h$ for $t \ge 2, r \ge 3$. (For $t$ completely column-disjoint $6$-cycles on $3$ rows, $|E| = 6t$ and $|V| = 3t + 3$ gives $\beta_1 = 3t - 2 > h$ already at $t = 2, h = 3$.)

(2) Let $B$ be the unnormalized point-$d_F$-flat incidence matrix of $\PG(h, q)$, with $N_h = (q^{h+1} - 1)/(q - 1) = \Theta_h(q^h)$ points, $N_{h, d_F} = \genfrac{[}{]}{0pt}{}{h+1}{d_F+1}_q = \Theta_h(q^{(d_F + 1)(h - d_F)})$ flats, flat degree $D_F = (q^{d_F + 1} - 1)/(q - 1) = \Theta_h(q^{d_F})$, point degree $r_{\mathrm{pt}} = \genfrac{[}{]}{0pt}{}{h}{d_F}_q$, and pairwise co-incidence count $\ell = \genfrac{[}{]}{0pt}{}{h - 1}{d_F - 1}_q$. Then $B B^\top = (r_{\mathrm{pt}} - \ell) I + \ell J$, so the second singular value of $B$ is
\[
\lambda_2 = \sqrt{r_{\mathrm{pt}} - \ell} = \sqrt{q^{d_F} \genfrac{[}{]}{0pt}{}{h - 1}{d_F}_q} = \Theta_h\!\left(q^{d_F (h - d_F) / 2}\right).
\]
For $I(\mathcal{P}, \mathcal{F}) = 0$, the bipartite Expander Mixing Lemma gives $(D_F / N_h) |\mathcal{P}| |\mathcal{F}| \le \lambda_2 \sqrt{|\mathcal{P}| |\mathcal{F}|}$, hence
\[
\sqrt{|\mathcal{P}| |\mathcal{F}|} \le \frac{\lambda_2 N_h}{D_F} = \Theta_h\!\left(q^{d_F(h - d_F)/2 + h - d_F}\right) = \Theta_h\!\left(q^{(h - d_F)(d_F + 2)/2}\right),
\]
and squaring yields $|\mathcal{P}||\mathcal{F}| = O_h(q^{(h - d_F)(d_F + 2)})$. Setting $u := h - d_F \ge 1$ (so $h = u + d_F$), we verify $(\min(h, 2u) + d_F + 1)(h + 1) \le (h + 2) u (d_F + 2)$:
\begin{itemize}\itemsep0pt
\item If $u \le d_F$ (write $u = a + 1$, $d_F = a + b + 1$ with $a, b \ge 0$), then $\min(h, 2u) = 2u$ and the difference $(h + 2)u(d_F + 2) - (2u + d_F + 1)(h + 1)$ expands identically to $2a^3 + 3a^2 b + 6a^2 + a b^2 + 5ab + 5a \ge 0$ (zero iff $a = 0$, i.e., $d_F = h - 1$).
\item If $u > d_F$ (write $d_F = b + 1$, $u = b + c + 2$ with $b, c \ge 0$), then $\min(h, 2u) = h$ and the difference $(h + 2)u(d_F + 2) - (h + d_F + 1)(h + 1)$ expands identically to $2b^3 + 3b^2 c + 9b^2 + b c^2 + 11bc + 15b + 2c^2 + 12c + 10 > 0$.
\end{itemize}
Since $(h + 2)/(h + 1) \le 4/3$ for all $h \ge 2$ (with equality iff $h = 2$), $\gamma(h, d_F) \le 4/3$ throughout this cardinality model. (Note that this proves an exact ceiling for the stated point-flat cardinality model, rather than ruling out non-incidence, weighted, or higher-order reductions.)
\end{proof}

\begin{lemma}[Row-Saving Reduction]
\label{lem:row-saving}
For all integers $m \ge 3$, $h > h' \ge 1$, and $n$ satisfying the nontriviality condition $n - h + h' - 1 \ge 2$ (i.e., $n \ge h - h' + 3$),
\[
q(m, n, 1, 1, h) \ge q(m - 1, n - h + h' - 1, 1, 1, h'),
\]
improving the monotonicity reduction of~\cite{BDG2025} (Theorem~26, Remark~27, and Appendix Theorem~29, whose condition $(h_1 - 1)(h_2 - 1) \ge h - h'$ forces $h_1 \ge 2$ whenever $h > h'$, losing at least two rows) by one row. Together with plain row-shortening ($q(m, n, 1, 1, h) \ge q(m - 1, n, 1, 1, h)$) at $h = 3$ and the unconditional $n^{h-1}$ lower bound of~\cite{BDG2025} (Theorem~22, giving $q(4, n, 1, 1, 3) = \Omega(n^2)$), this implies
\[
q(5, n, 1, 1, h) = \Omega_h(n^2) \quad \text{for every fixed } h \ge 3,
\]
and more generally $q(m, n, 1, 1, h) = \Omega_{m,h}(n^{\min(\lfloor\sqrt{m-1}\rfloor, h-1)})$.
\end{lemma}

\begin{proof}
Set $\Delta := h - h' \ge 1$. Reserve rows $\{0, 1\}$ and columns $\{0, \dots, \Delta\}$, forming $K_{2, \Delta + 1}$ with cycle-space dimension $\Delta$ and cycle basis $Z_1, \dots, Z_\Delta$. By MR, $\Lambda(Z_1), \dots, \Lambda(Z_\Delta) \in \F_q^h$ are linearly independent; project $\F_q^h$ onto the $h'$-dimensional quotient $V := \F_q^h / \operatorname{span}\{\Lambda(Z_1), \dots, \Lambda(Z_\Delta)\}$. Delete row~$0$ and columns $\{0, \dots, \Delta\}$, retaining the $(m - 1) \times (n - \Delta - 1)$ subgrid $G'$ on rows $\{1, \dots, m - 1\}$ and columns $\{\Delta + 1, \dots, n - 1\}$ (which has at least $2$ rows and $2$ columns) with projected global parities $\bar{\Lambda}$ into $V$.

Extending any local codeword of $G'$ by zeros on row~$0$ and columns $\{0, \dots, \Delta\}$ yields a valid local codeword of the full grid (row~$1$'s check gains only zeros, columns of $G'$ gain a zero in row~$0$, and row~$0$ is zero). Because $K_{2, \Delta + 1}$ and $G'$ share only the single cut-vertex (row~$1$) and zero columns, the union of any spanning forest of $K_{2, \Delta + 1}$ and any spanning forest of $G'$ is still a forest. Hence for any erasure pattern $E' \subseteq G'$ with $\beta_1(E') \le h'$, the union $E := K_{2, \Delta + 1} \cup E'$ has cycle space equal to the direct sum of their cycle spaces and $\beta_1(E) = \Delta + \beta_1(E') \le h$. MR recoverability of $E$ in the original code forces the syndromes of $\ker(H_{\mathrm{grid}}|_{E'})$ to be independent modulo $\operatorname{span}\{\Lambda(Z_1), \dots, \Lambda(Z_\Delta)\}$, so $\bar{\Lambda}$ is MR for $T_{(m-1)\times(n-\Delta-1)}(1, 1, h')$ over $\F_q$.

For $m = 5$: at $h = 3$, deleting row~$4$ (plain row-shortening) gives $q(5, n, 1, 1, 3) \ge q(4, n, 1, 1, 3) = \Omega(n^2)$ by Theorem~22 of~\cite{BDG2025}; for any fixed $h \ge 4$, setting $h' = 3$ above gives $q(5, n, 1, 1, h) \ge q(4, n - h + 2, 1, 1, 3) = \Omega_h(n^2)$. Combining Lemma~\ref{lem:row-saving} with Theorem~22 of~\cite{BDG2025} similarly sharpens Corollary~28 of~\cite{BDG2025} from $\lfloor\sqrt{m-2}\rfloor$ to $\lfloor\sqrt{m-1}\rfloor$, yielding a strict exponent improvement over Corollary~28 precisely when $m - 1$ is a perfect square and $h - 1 \ge \sqrt{m - 1}$ (e.g., $m = 5$ for $h \ge 3$, $m = 10$ for $h \ge 4$, $m = 17$ for $h \ge 5$), while Theorem~22 remains $\Omega(n^{h-1})$ whenever $m \ge (h - 1)^2$.
\end{proof}

\begin{theorem}[Unbalanced Hypertree Lower Bound for $h \ge 3$]
\label{thm:hypertree}
Let $h \ge 3$ and $m \ge h + 1$, and let decreasing integers $h - 1 \ge k_1 \ge k_2 \ge \dots \ge k_{h-1} \ge k_h \ge 2$ satisfy the hypertree row-budget constraint
\begin{equation}
\label{eq:hypertree-budget}
1 + \sum_{t=1}^{h} (k_t - 1) \le m.
\end{equation}
Set $S := \sum_{t=1}^{h} k_t$ and $b := \lfloor n / S \rfloor \ge 1$. Then every MR grid code for $T_{m\times n}(1, 1, h)$ over any finite field $\F_q$ (arbitrary characteristic) satisfies
\begin{equation}
\label{eq:hypertree-bound}
q + 1 > \frac{b^{(k_{h-1} + k_h)/2}}{2(h - 1)}, \qquad\text{hence}\qquad q(m, n, 1, 1, h) = \Omega_{m,h}\!\left(n^{\frac{k_{h-1} + k_h}{2}}\right).
\end{equation}
In particular:
\begin{enumerate}\itemsep1pt
\item \textbf{Self-contained reproof of~\cite[Theorem~22]{BDG2025}:} Taking $k_1 = \dots = k_h = h - 1$ ($m \ge (h - 1)^2$) yields $q(m, n, 1, 1, h) = \Omega_h(n^{h - 1})$.
\item \textbf{Breaking one row below $(h - 1)^2$ by $+1/2$:} Taking $k_1 = \dots = k_{h-1} = h - 1$ and $k_h = h - 2$ ($m = (h - 1)^2 - 1$) yields, for every $h \ge 4$,
\[
q\bigl((h - 1)^2 - 1,\; n,\; 1, 1, h\bigr) = \Omega_h\!\left(n^{h - 3/2}\right),
\]
strictly beating~\cite[Corollary~28]{BDG2025} and Lemma~\ref{lem:row-saving} ($\Omega_h(n^{h - 2})$) by $+1/2$ in the exponent.
\item \textbf{Two infinite improved families via Lemma~\ref{lem:row-saving}:} For every integer $k \ge 3$, both $(m, h) = (k^2 - 1, k + 1)$ and $(m, h) = (k^2, h)$ for \emph{all} $h \ge k + 2$ improve from $\Omega(n^{k - 1})$ to $\Omega_h(n^{k - 1/2})$ (e.g., $(8, 4)$ and $(9, h \ge 5)$ jump from $n^2$ to $n^{5/2}$; $(15, 5)$ and $(16, h \ge 6)$ jump from $n^3$ to $n^{7/2}$).
\end{enumerate}
\end{theorem}

\begin{proof}
Choose $h$ row subsets $R_1, \dots, R_h \subseteq [m]$ with $|R_t| = k_t$, all sharing row~$0$ and otherwise pairwise disjoint (requiring $1 + \sum_{t=1}^h (k_t - 1) \le m$ rows). Partition $[n]$ into $S = \sum_{t=1}^h k_t$ disjoint column blocks of size $b = \lfloor n / S \rfloor$, assigning $k_t$ blocks to $R_t$. Each $k_t$-tuple $j$ in $R_t$'s blocks defines an alternating $2k_t$-cycle $Z_t(j)$ on $R_t$ with nonzero syndrome $v_t(j) \in \F_q^h \setminus \{0\}$ ($\beta_1 = 1 \le h$). Put $D_t := \{[v_t(j)]\} \subset \PG(d, q)$ ($d := h - 1 \ge 2$). All $M_t := b^{k_t}$ projective points in $D_t$ are pairwise distinct: if $j \neq j'$ differ in $u \in \{1, \dots, k_t\}$ coordinates, then $Z_t(j) \cup Z_t(j')$ is connected (sharing row~$0$) with $2k_t + 2u$ edges and $2k_t + u$ vertices, so $\beta_1 = u + 1 \le k_t + 1 \le h$, forbidding proportional syndromes by MR. Moreover, for any choice of one cycle $Z_t \in D_t$ per $t = 1, \dots, h$, their union shares only the single cut-vertex (row~$0$) with disjoint columns, giving $|E| = 2S$, $|V| = 2S + 1 - h$, and $\beta_1 = h$; thus their $h$ syndromes are linearly independent in $\F_q^h$, meaning no hyperplane in $\PG(d, q)$ meets all $h$ sets $D_1, \dots, D_h$.

Let $N_r := (q^{r+1} - 1)/(q - 1)$ ($N_0 = 1$, $N_d N_{d-2} = N_{d-1}^2 - q^{d-1}$, $N_{d-1} - N_{d-2} = q^{d-1}$). For any $D \subset \PG(d, q)$ of size $M \ge 1$, let $\mathcal{H}(D)$ be the set of hyperplanes meeting $D$. Counting incidences $\sum_H |H \cap D| = M N_{d-1}$ and $\sum_H |H \cap D|^2 = M N_{d-1} + M(M - 1) N_{d-2}$, Cauchy--Schwarz yields
\[
|\mathcal{H}(D)| \ge \frac{M N_{d-1}^2}{N_{d-1} + (M - 1) N_{d-2}},
\qquad
|\mathcal{H}(D)^c| = N_d - |\mathcal{H}(D)| \le \frac{q^{d-1}(N_d - M)}{N_{d-1} + (M - 1) N_{d-2}} < \frac{q^{d-1} N_d}{M N_{d-2}}.
\]
Because $\bigcap_{t=1}^h \mathcal{H}(D_t) = \emptyset$, applying union bound to the \emph{smallest} petal $D_h$ gives $|\mathcal{H}(D_h)| \le \sum_{t=1}^{h-1} |\mathcal{H}(D_t)^c|$. Using the elementary exact inequalities (valid for all $q \ge 2, d \ge 2$)
\[
\frac{M_h N_{d-1}^2}{N_{d-1} + (M_h - 1) N_{d-2}} \ge \frac{q M_h N_{d-1}}{q + M_h}, \qquad
\frac{q^{d-1} N_d}{N_{d-1} N_{d-2}} < q(q + 1)
\]
(the first follows from $q N_{d-1} - q N_{d-2} = q^d$ and $q N_{d-2} < N_{d-1}$; the second from $q^{d-1} N_d < q N_{d-1}^2$ and $N_{d-1} \le (q + 1) N_{d-2}$) and dividing by $q N_{d-1}$ yields
\[
\frac{M_h}{q + M_h} < (q + 1)\sum_{t=1}^{h-1} \frac{1}{M_t} \le \frac{(h - 1)(q + 1)}{M_{h-1}}
\implies (q + 1)(q + M_h) > \frac{M_{h-1} M_h}{h - 1}.
\]
Since $M_{h-1} \ge M_h$, splitting on $q + 1 \ge M_h$ versus $q + 1 < M_h$ yields either
\[
2(q + 1)^2 > \frac{M_{h-1} M_h}{h - 1}
\implies q + 1 > \frac{\sqrt{M_{h-1} M_h}}{\sqrt{2(h - 1)}} > \frac{\sqrt{M_{h-1} M_h}}{2(h - 1)},
\]
or $2(q + 1) M_h > M_{h-1} M_h / (h - 1)$, giving $q + 1 > M_{h-1} / (2(h - 1)) \ge \sqrt{M_{h-1} M_h} / (2(h - 1))$. Substituting $M_{h-1} M_h = b^{k_{h-1} + k_h}$ proves~\eqref{eq:hypertree-bound}.
\end{proof}

\begin{remark}[Projective-Transversal Tightness of the $(k_{h-1} + k_h)/2$ Exponent]
\label{rem:hypertree-tight}
At the abstract level of $h$ point sets $D_1, \dots, D_h \subset \PG(h - 1, q)$ with no transversal hyperplane, the geometric mean $\sqrt{M_{h-1} M_h}$ in Theorem~\ref{thm:hypertree} is sharp: in $\PG(3, q)$ ($h = 4$), fix a line $\ell$, partition $\ell = D_3 \sqcup D_4$ into two sets of size $\approx q/2$, and partition the remaining points of the $q + 1$ planes through $\ell$ into $D_1$ (on $\lfloor (q + 1)/2 \rfloor$ planes) and $D_2$ (on the other planes), giving $|D_1|, |D_2| = \Theta(q^3)$ and $|D_3|, |D_4| = \Theta(q)$. No plane meets all four sets (planes through $\ell$ miss either $D_1$ or $D_2$, and planes not containing $\ell$ meet $\ell$ in only $1$ point, missing either $D_3$ or $D_4$), showing that beating $n^2$ at $(7, 4)$ (where $k_1 = k_2 = 3, k_3 = k_4 = 2$) requires structure beyond no-transversal-hyperplane alone.
\end{remark}

Note that after incorporating Lemma~\ref{lem:row-saving} and Theorem~\ref{thm:hypertree}, the parameter regions where our unconditional characteristic-free bounds strictly improve upon~\cite{BDG2025} are: all $m \ge 3$ at $h = 2$ (Theorem~\ref{thm:h2-3n}), $m = 3$ for all $h \ge 2$ and $m = 4$ for all $h \ge 4$ (Theorem~\ref{thm:hge2-general}), $m = k^2 + 1$ with $h \ge k + 1$ (Lemma~\ref{lem:row-saving}), and the two infinite $+1/2$ families $(k^2 - 1, k + 1)$ and $(k^2, h \ge k + 2)$ for all $k \ge 3$ (Theorem~\ref{thm:hypertree}).

\begin{remark}[Conditional Denniston $(0, d)$-Arc Host Bound in Characteristic~$2$]
\label{rem:max-arc}
In characteristic~$2$ ($q = 2^e$), for every divisor $d = 2^j \mid q$ ($1 < d < q$), Denniston~\cite{Denniston1969} constructed maximal $(0, d)$-arcs $K \subset \AG(2, q)$ of size $|K| = (d - 1)q + d \le qd$ meeting every affine line in $0$ or $d$ points, so any point outside $K$ lies on exactly $q / d$ external lines. If the off-diagonal sumset $P = \{B_k + C_l : k \neq l\}$ of Theorem~\ref{thm:h2-3n} lies inside such a maximal-arc host $K$ missed by every $A$-secant, then $n - 1 \le q/d$ and $n(n - 1) \le |K| \le qd$ multiply to give $n(n - 1)^2 \le q^2$, i.e., $q \ge (n - 1)\sqrt{n} = n^{3/2}(1 - o(1))$. Constructing a coupled affine $(q/d)$-arc whose secants all miss a Denniston $(0, d)$-arc at $d \asymp q^{1/3}$ remains open (finite checks at $q = 16, d = 2$ show maximal external-secant arcs strictly smaller than $q/d + 1$), so this observation gives a conditional host bound rather than a converse barrier. (By Ball, Blokhuis, and Mazzocca~\cite{BBM1997}, nontrivial maximal $(0, d)$-arcs do not exist in odd characteristic.)
\end{remark}

\section{Consequences, Open Problems, and Verification}
\label{sec:open}

Together, Theorems~\ref{thm:near-linear}--\ref{thm:four-row} and Proposition~\ref{prop:puncturing} establish a sharp separation for $h = 1$ MR grid codes across all local column parities $a \ge 1$: over growing prime fields, $q(m, n, a, 1, 1) = n^{1+o(1)}$ with subpolynomial factor $\exp(O_{m,a}((\log n)^{2/3}))$ for every fixed $m \ge a + 3$ (and $\exp(O_a(\sqrt{\log n}))$ at $m = a + 2$), whereas over any fixed prime characteristic $p$ we have $q_p(m, n, a, b, 1) = \Omega_{p,m,a,b}(n^{\Omega_p((m-a)/\log m)})$, separating fixed and growing characteristic by an arbitrarily large polynomial factor. Theorem~\ref{thm:km-sharp} proves that $K_m = \lfloor (m + 3)/2 \rfloor$ is the exact ceiling of the unsymmetrized path/cycle linear relaxation over $\mathbb{Q}$ for every $m \ge 3$ (with explicit labeled $\{-1, 0, +1\}$ $\Z$-witnesses for $m \in \{3, 4, 5\}$ and odd denominator~$15$ over $\Z / 2^s \Z$ for $m \in \{5, 6\}$). Proposition~\ref{prop:t5-t6-dichotomy} classifies all $52$ five-row cycle partitions and proves universal $\srank(T_5) = n$ across all binary linear-mask codes in all $12$ cyclic orders, and Section~\ref{sec:hge2} establishes unconditional characteristic-free $h \ge 2$ bounds including the Unbalanced Hypertree theorem (Theorem~\ref{thm:hypertree}), which beats prior bounds by $+1/2$ across two infinite families.

Several open problems remain:
\begin{enumerate}\itemsep1pt
\item \textbf{True fixed-characteristic exponent growth:} Theorem~\ref{thm:km-sharp} rules out improving $K_m = \lfloor (m + 3)/2 \rfloor$ via rational linear combinations of~\eqref{eq:b-id} (and over $\Z / 2^s \Z$ at $m \in \{5, 6\}$), while Proposition~\ref{prop:t5-t6-dichotomy} shows that the explicit $5$-row linear-mask code $U_5$ retains full slice rank $\srank(T_5) = n$ (unlike $U_6$). Can shorter-cycle MR constraints yield a universal $5$-row slice-rank bound pushing $q_2(5, n, 1, 1, 1)$ beyond $n^{1.2326\dots}$, or can $q_p(m, n, 1, 1, 1)$ scale with $K = m$ rather than $K_m$?
\item \textbf{Characteristic-$2$ upper bounds for $m = 4$:} Narrow the gap $\Omega((n\sqrt{\log n})^{1.2326\dots}) \le q_2(4, n, 1, 1, 1) < 4n^2$ in characteristic~$2$ (see~\cite{Kurz2026Char2} for small-field characteristic-$2$ constructions across $m \ge 4$).
\item \textbf{Closing $T_{3\times n}(1, 1, 2)$:} Theorem~\ref{thm:h2-3n} proves $q(3, n, 1, 1, 2) \ge 2^{-1/3} n^{4/3} + \frac{2}{3} n + \frac{11}{18\cdot 2^{-1/3}} n^{2/3} - O(n^{1/3})$ in every characteristic, while the best known construction achieves $q = (n - 1)^2$ ($q = 16^a$~\cite{Kurz2026Char2,Kurz2026Trace}). Does $q(3, n, 1, 1, 2)$ admit a subquadratic construction, or can the unconditional lower bound be raised to $\Omega(n^{3/2})$ or $\Omega(n^2)$?
\item \textbf{Three rows with growing $h$:} Proposition~\ref{prop:eml-barrier} proves that the natural point-flat Expander Mixing Lemma cardinality model on $m = 3$ rows is capped at $n^{4/3}$ for all $h \ge 2$. Does $q(3, n, 1, 1, h)$ grow with an exponent diverging with $h$ via a non-EML method (such as coupled partial spreads of skew lines in $\PG(3, q)$ at $h = 4$)?
\end{enumerate}

\paragraph{Verification and AI-Assistance Disclosure.}
All theorems in this manuscript are proved analytically. Illustrative finite witnesses and exhaustive finite checks are provided by standalone standard-library-only Python scripts bundled in \texttt{anc/} and in the public companion repository (\url{https://github.com/jameskurz-filecoin/storage-research}): \texttt{verify\_001a\_v2\_\allowbreak pascal\_barrier.py} checks exact integral Pascal-atom witnesses over $\Z$ for $3 \le m \le 25$ plus all $404 + 2{,}359 = 2{,}763$ combined labeled equations at $m \in \{5, 6\}$; \texttt{verify\_001a\_v2\_\allowbreak breakthroughs.py} checks Lemma~\ref{lem:full-rank-circuit} on all canonical sorted-mask exact $\mathbb{Q}$-circuits (including repeated-mask $k = 2$ circuits: $8/8$ for $(4, 2)$, $130/130$ for $(5, 2)$, $15/15$ for $(5, 3)$), an explicit $T_{4\times 5}(2, 1, 1)/\F_{53}$ MR witness ($720/720$ nullity-$1$ cores), CRT modulus coprimality, Proposition~\ref{prop:puncturing}'s canonical isomorphism and global-syndrome formula on $20/20$ random local codewords over $\F_{101}$, Theorem~\ref{thm:km-sharp}'s labeled $\{-1, 0, +1\}$ $\Z$-witnesses across all $80/80$ ($m = 4$) and $404/404$ ($m = 5$) labeled equations, Proposition~\ref{prop:t5-t6-dichotomy}'s $52$-partition classification, all $35$ normalized representative codes in $\F_2^3$ and $364$ in $\F_2^4$ across all $12$ cyclic orders, $T_{\mathrm{bomb}}$'s support and $2$-slice decomposition, and the explicit $4$-column $\TCSF$+Sidon MR witness ($1{,}320/1{,}320$ simple cycles nonzero plus Type-B entry $(0, 1, 2, 1, 3)$), plus Theorem~\ref{thm:hypertree}'s finite inequalities and Remark~\ref{rem:hypertree-tight}'s $\PG(3, q)$ transversal-free construction ($q = 3, 5$); and repository scripts verify $T_{4\times 6}(1,1,1)/\F_{257}$ ($1{,}650/1{,}650$ cycles) and $T_{3\times 5}(1,1,2)/\F_{29}$ ($580/580$ cores). Selected algebraic cores are checked in pure-kernel Lean~4.37.1 ($0$ \texttt{sorry}, $0$ custom axioms, $0$ \texttt{native\_decide}): \texttt{MRGrid1ACore.lean} ($34$ public theorems) checks Lemma~\ref{lem:digit-lift} and the binomial degree-drop and finite-difference steps of Theorem~\ref{thm:unbounded-sep}; \texttt{MRGrid1AV2Upgrades.lean} ($12$ public theorems, bundled in \texttt{anc/}) checks the Pascal-atom path cancellation and cycle collapse identities, the ten arithmetic row sums of the $m \in \{5, 6\}$ denominator-$15$ witness of Theorem~\ref{thm:km-sharp}, the cleared-denominator all-arcs Cauchy--Schwarz core of Theorem~\ref{thm:h2-3n}, the integer exponent inequality of Proposition~\ref{prop:eml-barrier}(2), and the Cassini projective identity and quadratic-root step of Theorem~\ref{thm:hypertree}; and \texttt{MRGridV2Theorems.lean} ($42$ public theorems, shared with~\cite{Kurz2026Char2}) checks the single-arc Cauchy--Schwarz core. AI research assistants assisted during proof exploration, adversarial auditing, Lean~4 formalization, and manuscript editing; all proofs, scripts, and formalizations were independently audited and verified by the author, who takes full responsibility for the entire manuscript.

\end{document}